\documentclass[prd,aps,showpacs,tightenlines, 10pt, reprint,nofootinbib,superscriptaddress,floatfix,twocolumn]{revtex4-2}

\usepackage[utf8]{inputenc} 
\usepackage{acronym}
\usepackage{amsmath}
\usepackage{amsthm}  
\usepackage{amssymb}
\usepackage{mathtools}
\usepackage{phaistos}
\usepackage{graphicx}
\usepackage[section]{placeins}
\usepackage{orcidlink}
\usepackage{enumerate}

\usepackage{physics}
\usepackage{IEEEtrantools}  
\usepackage{xspace}
\usepackage{cancel}
\usepackage[normalem]{ulem} 

\usepackage{array}
\newcolumntype{C}[1]{>{\centering\arraybackslash}p{#1}}
\usepackage[absolute,overlay]{textpos}

\usepackage{cellspace}
\usepackage{comment}
\usepackage{epsfig}
\usepackage{multirow} 
\usepackage{color}
\usepackage[export]{adjustbox} 
\usepackage{floatrow}
\usepackage{float}
\usepackage[font=small,labelfont=bf,justification=Justified]{caption}
\usepackage{subcaption}
\usepackage{makecell}
\usepackage[titles]{tocloft}
\usepackage{titlesec}

\usepackage{verbatim}
\newfloatcommand{capbtabbox}{table}[][\FBwidth]
\usepackage{tabularx}
\usepackage{units}
\usepackage[T1]{fontenc}
\usepackage[normalem]{ulem} 
\usepackage{slashed}
\usepackage{bbold}
\hypersetup{
    colorlinks,
    linkcolor={red!60!black},
    citecolor={blue!50!black},
    urlcolor={blue!80!black}
}
\allowdisplaybreaks

\advance\cftsecnumwidth 0.5em\relax
\advance\cftsubsecindent 0.5em\relax
\advance\cftsubsecnumwidth 0.5em\relax

\newcommand{\rmi}[1]{{\mbox{\scriptsize #1}}}
\newcommand{\rmii}[1]{{\mbox{\tiny\rm{#1}}}}

\newcommand{\MPl}{M_\mathrm{Pl}}
\newcommand{\UBL}{U(1)_\rmii{B-L}}
\newcommand{\mZPrime}{m_\rmii{$Z$'}}
\newcommand{\gbl}{g_\rmii{B-L}}

\newcommand{\MZ}{m_\rmii{$Z$}}

\newcommand{\lamh}{\lambda_h}
\newcommand{\lamphi}{\lambda_\varphi}
\newcommand{\lamp}{\lambda_p}

\newcommand{\Ti}{T_i}

\newcommand{\Troll}{T_\mathrm{roll}}

\newcommand{\TRH}{T_\rmi{rh}}
\newcommand{\Tqcd}{T_\rmii{QCD}}
\newcommand{\vhqcd}{v_{h,\rmii{QCD}}}
\newcommand{\mQCD}{m_{\varphi,\rmii{QCD}}}

\newcommand{\MeV}{\mathrm{MeV}}
\newcommand{\GeV}{\mathrm{GeV}}

\newcommand{\Vcw}{V_\rmi{cw}}

\newcommand{\Veff}{V_\rmi{eff}}

\newcommand{\Vtree}{V_\rmi{tree}}

\newcommand{\lamphiThree}{\lambda_{\varphi,3}}

\newcommand{\mPhiThree}{m_{\varphi,3}}
\newcommand{\vphi}{v_\varphi}
\newcommand{\muHsim}{(\mu/H)_\rmi{sim}}

\titleformat{\section}
  {\centering\normalfont\fontsize{10}{15}\bfseries}{\thesection}{1em}{}
\titleformat{\subsection}
  {\centering\normalfont\fontsize{10}{15}\bfseries}{\thesubsection}{1em}{}

\begin{document}

\begin{textblock*}{\textwidth}[1,0](200mm,10mm)
\noindent
\flushright
KA-TP-42-2026
\end{textblock*}

\vspace*{0.05cm}
\title{Supercooled tachyonic phase transition on the lattice}

\author{Morten Will}
\email{will@itp.uni-frankfurt.de} 
\affiliation{Institute for Theoretical Physics, Goethe University, 60438 Frankfurt am Main, Germany}

\author{Daniel Schmitt\,\orcidlink{0000-0003-3369-2253}}
\email{daniel.schmitt@kit.edu} 
\affiliation{Institute for Astroparticle Physics (IAP), Karlsruhe Institute of Technology (KIT), Hermann-von-Helmholtz-Platz 1, 76344 Eggenstein-Leopoldshafen, Germany}
\affiliation{Institute for Theoretical Physics (ITP), Karlsruhe Institute of Technology (KIT), Wolfgang-Gaede-Str.~1, 76131 Karlsruhe, Germany}
\affiliation{Institute for Theoretical Physics, Goethe University, 60438 Frankfurt am Main, Germany}

\begin{abstract}
Classically scale-invariant~(CSI) Standard Model extensions generate periods of supercooling in the early Universe.
In a large part of the model parameter space, the exit from supercooling is not driven by bubble percolation.
Instead, the symmetry-breaking scalar field rolls through an unstable region of its effective potential, triggering a tachyonic phase transition that preheats the supercooled Universe.
We simulate the non-linear stage of such a transition on the lattice, using a surrogate potential that is numerically tractable.
We extrapolate our results to the CSI $\UBL$ model and extract the resulting stochastic gravitational wave background, whose amplitude is consistent with previous semi-analytic estimates.
Most of the viable parameter space is within reach of future observatories.
We provide spectral fit templates, allowing our results to be mapped to other CSI models.
\end{abstract}

\maketitle
        

\section{Introduction}
The first strong evidence for a stochastic gravitational wave background~(SGWB) from pulsar timing arrays~\cite{NANOGrav:2023ctt,NANOGrav:2023gor,NANOGrav:2023hde,NANOGrav:2023hfp,NANOGrav:2023hvm,NANOGrav:2023icp,NANOGrav:2023tcn,NANOGrav:2023pdq,Antoniadis:2023aac,Antoniadis:2023lym,Antoniadis:2023ott,Antoniadis:2023puu,Antoniadis:2023xlr,Smarra:2023ljf,Manchester:2013ndt,Perera:2019sca,Reardon:2015kba,Manchester:2012za,Kerr:2020qdo} underscores the great discovery potential of gravitational-wave~(GW) astronomy. 
An SGWB may be of cosmological origin~\cite{Caprini:2018mtu}, sourced by processes in the early Universe at yet unexplored energy scales. Such a signal would carry information about the particle content and thermal history of the Universe that is otherwise inaccessible. 
In light of future observatories such as the Laser Interferometer Space Antenna~(LISA)~\cite{2017arXiv170200786A,LISACosWG:2022jok}, it is therefore crucial to identify all potential sources and to refine theoretical predictions.

First-order phase transitions~(FOPTs) are particularly promising GW sources in the early Universe. 
The strongest signals with the best detection prospects are generated within classically scale-invariant~(CSI) Standard Model~(SM) extensions~\cite{Meissner:2006zh,Foot:2007iy,Espinosa:2008kw,Iso:2009ss,Iso:2009nw,Iso:2012jn,Farzinnia:2013pga,Englert:2013gz,Hashimoto:2013hta,Khoze:2014xha,Hur:2011sv,Heikinheimo:2013fta,Holthausen:2013ota,Kubo:2014ova,Ametani:2015jla,Kubo:2015joa,Jinno:2016knw,Hatanaka:2016rek,Baratella:2018pxi,Marzo:2018nov,Ellis:2018mja,Ellis:2020nnr,deBoer:2024jne,Kierkla:2022odc,Kierkla:2023von,Kierkla:2025qyz,Kierkla:2025vwp,Goncalves:2024lrk,Goncalves:2025uwh,Balan:2025uke,Christiansen:2025xhv,Kierkla:2026bnm,Puchades-Ibanez:2026ksh,Tasillo:2026bgp,Kuss:2026hnr}, providing a dynamical explanation of the electroweak scale.
As tree-level mass terms are prohibited, these models induce long periods of supercooling, where the Universe undergoes an intermediate stage of thermal inflation that typically ends through the nucleation of true vacuum bubbles.

In~\cite{Schmitt:2024pby} it was shown that a large part of the CSI model parameter space features a different symmetry-breaking pattern.
Thermal inflation continues to temperatures below the QCD scale~\cite{Iso:2017uuu,vonHarling:2017yew,Sagunski:2023ynd}, where classical scale invariance is broken through quark condensation.
If bubble percolation is sufficiently suppressed, the symmetry-breaking scalar simply rolls towards the true vacuum when the thermal potential barrier vanishes.
When the field crosses the tachyonic region of its effective potential~\cite{Felder:2000hj,Felder:2001kt,Garcia-Bellido:2001dqy,Copeland:2002ku,Tranberg:2003gi,Desroche:2005yt,Suyama:2006sr,Garcia-Bellido:2007fiu,Dufaux:2007pt,Dufaux:2008dn,Buchmuller:2012wn,Buchmuller:2013dja,Tranberg:2017lrx,Rubio:2019ypq,He:2020ivk, Karam:2021sno,Tomberg:2021bll,Koivunen:2022mem,Dux:2022kuk,Brummer:2024ejc,Figueroa:2017vfa,Bea:2021zol,Dutka:2025oqt}, long-wavelength modes become unstable, grow exponentially, and preheat the supercooled Universe.
The logarithmically flat potentials in CSI models allow the characteristic scale of the fluctuations to be of the order of the Hubble radius~\cite{Schmitt:2024pby}.\footnote{Recently, it was shown that the tachyonic resonance also has a sizable impact on nucleating bubbles in supercooled FOPTs~\cite{Kulejewski:2026rlb}.}

During such a \textit{tachyonic phase transition}, large sub-horizon gradients are generated that quickly render the system non-linear.
In this work, we therefore resort to lattice simulations using the \texttt{CosmoLattice} software~\cite{Figueroa:2020rrl,Figueroa:2021yhd,Figueroa:2023xmq,Baeza-Ballesteros:2025tme,Baeza-Ballesteros:2026uao} to refine the predictions from~\cite{Schmitt:2024pby}.
Due to the large scale hierarchy in CSI models, we employ a surrogate potential that matches the IR properties of the full model while allowing for efficient simulations.
We study the real-time dynamics of the scalar field undergoing the tachyonic resonance and compute the resulting GW spectrum, which is controlled by the ratio of the initial tachyonic growth rate and the Hubble rate.
We then extrapolate our numerical results to the CSI $\UBL$ SM extension and confirm the previously estimated GW amplitude~\cite{Schmitt:2024pby}.
We show that our mechanism opens a large part of the model parameter space to future observatories, including LISA and the Einstein Telescope~(ET)~\cite{Punturo:2010zz}.
The shape of the spectrum may moreover
offer a way to distinguish conformal models from more conventional FOPTs.
Our fit templates make it straightforward to extend our analysis to different CSI SM extensions.

In sec.~\ref{sec:supercooled_universe}, we introduce our benchmark model and outline the dynamics of a tachyonic phase transition.
In sec.~\ref{sec:numerics}, we describe our lattice setup and numerical results, before presenting the observational prospects in sec.~\ref{sec:obs_prospects}.
Finally, we discuss the limitations of our simulations in sec.~\ref{sec:limitations} and conclude in sec.~\ref{sec:conclusions}.

\section{Supercooled early Universe}\label{sec:supercooled_universe}
First, we describe the dynamics of supercooling in the early Universe. 
We introduce our benchmark model, discuss the conditions to trigger a tachyonic phase transition, and give some analytic intuition for the strength of the GW signal.

\paragraph*{\bf Model.} 
As a benchmark model, we choose the CSI $\UBL$ extended SM~\cite{Iso:2009ss}.\footnote{Our results can easily be re-mapped to other CSI SM extensions, such as more general dark $U(1)$ gauge groups~\cite{Christiansen:2025xhv,Kierkla:2025vwp,Balan:2025uke} or the $SU(2)\mathrm{cSM}$~\cite{Prokopec:2018tnq,Kierkla:2022odc,Kierkla:2023von,Kierkla:2025qyz}.}
Besides the SM particle content, the model contains an additional scalar field $\Phi = (\varphi + iG)/\sqrt{2}$, three right-handed neutrinos $N_\rmii{R}^i$, and a $Z'$ gauge boson.
The theory is scale-invariant at the classical level, hence the scalar potential is
\begin{equation}\label{eq:VTree}
    \Vtree = \lamphi \Phi^4 + \lamh H^4 - \lamp \Phi^2 H^2 \, ,
\end{equation}
with $H = (G_+, (h+iG_0)/\sqrt{2})$ being the SM Higgs doublet. 
In the absence of mass terms, electroweak symmetry breaking is triggered dynamically in the early Universe. 
First, the $\UBL$ symmetry is broken through radiative corrections~\cite{Coleman:1973jx}, which generates a mass for the $Z'$ boson,
\begin{equation} \label{eq:mZPrime}
    \mZPrime = 2 \gbl \vphi \, ,
\end{equation}
where $\vphi$ is the classical background field value of the symmetry-breaking scalar and $\gbl$ is the $\UBL$ gauge coupling.
Through the portal term, the negative SM Higgs mass term is generated by matching
\begin{equation} \label{eq:fix_model_params}
    \lamp \simeq 2 \frac{\mu_{h,\rmii{SM}}^2}{v_\varphi^2}  \, , \quad \mathrm{for} \quad m_h = 125.10\,\GeV\,,
\end{equation} 
where $\mu_{h,\rmii{SM}}^2 \simeq (88.45\,\GeV)^2$.
Neglecting the right-handed neutrino Yukawa couplings, which do not affect the dynamics unless $m_{N_\rmii{R}} \sim \mZPrime$, the model has two input parameters, $\gbl$ and $\mZPrime$.\footnote{The scalar quartic $\lamphi$ is fixed by the Coleman-Weinberg relation $\lamphi = \gbl^4/\pi^2$ at the input scale $\mu = \mZPrime$. 
Furthermore, we assume vanishing kinetic mixing $\tilde{g}$ at the electroweak scale $\mu = \MZ$. See~\cite{Schmitt:2024pby} for a detailed description on how to fix the input parameters.}
Experimental $Z'$ searches~\cite{ATLAS:2017fih,Escudero:2018fwn} constrain $\mZPrime~\gg~\Lambda_\rmii{EW}~\sim~\mathcal{O}(\mathrm{TeV})$, such that $\vphi \gg v_h$, where $v_h \approx 246\,\mathrm{GeV}$ is the SM Higgs vacuum expectation value~(vev).
Then, symmetry breaking proceeds in two well-separated steps~\cite{Prokopec:2018tnq},
\begin{equation}
    (\varphi,h) = (0,0) \to (\vphi,0) \to (\vphi,v_h) \, .
\end{equation}
The temperature at which the Universe transitions to the Higgs phase is hence dictated by when $\UBL$ symmetry breaking takes place.

To this end, let us inspect the impact of thermal corrections in the $\UBL$ direction of field space.
In the dimensionally-reduced~(3d) effective field theory~\cite{Kajantie:1995dw,Ekstedt:2022bff}, the leading-order~(LO) thermal effective potential reads~\cite{Kierkla:2025vwp,Kierkla:2026bnm}
\begin{equation}\label{eq:V_LO_3d}
\begin{split}
    V_\rmii{LO}^\rmii{EFT}(\varphi_3, T) = \frac{1}{2} \mPhiThree^2 \varphi_3^2 
    + \frac{1}{4}  \lamphiThree \varphi_3^4 - \mathcal{O}(\gbl^3) \, ,
\end{split}
\end{equation}
where $\lamphiThree$ contains the usual Coleman-Weinberg contributions, and the thermal mass is given by
\begin{align}\label{eq:scalar_thermal_mass_LO}
    \mPhiThree^2 &= \gbl^2 T^2 + \mathcal{O}(\gbl^4)\, .
\end{align}
In the absence of tree-level mass terms, the effective scalar mass around the origin, i.e., the curvature of the effective potential, is always positive.
A thermal barrier persists even at very small temperatures, which prevents $\varphi$ from transitioning to the true vacuum.

In a large part of model parameter space, this significantly delays electroweak symmetry breaking.
If the tunneling rate is sufficiently suppressed, the Universe is stuck in the metastable vacuum until the radiation energy density becomes subdominant to the false vacuum energy determined from the thermal effective potential~$\Veff(\varphi,T)$.
This occurs at a temperature $\Ti$, defined through
\begin{equation}
    \rho_r(\Ti) = \Veff(0,\Ti) \, ,
\end{equation}
where $\rho_r(\Ti) = (\pi^2/30) g_\star T_i^4$, is the energy density of the radiation bath, with $g_\star$ being the number of relativistic degrees of freedom.
This marks the onset of an intermediate period of thermal inflation~\cite{Lyth:1995ka,Barreiro:1996dx}, the duration of which determines the fate of the early Universe.

\paragraph*{\bf QCD-sourced tachyonic phase transition.}
For gauge couplings $\gbl \gtrsim 0.25$, $\UBL$ and electroweak symmetry breaking occur through a FOPT above the QCD scale, leaving a relic GW background from bubble dynamics~\cite{Iso:2017uuu,Marzo:2018nov,Ellis:2020nnr}.

In the following, we consider the regime of smaller gauge couplings, $\gbl \lesssim 0.25$.
Then, tunneling is strongly suppressed such that the Universe remains trapped in the false vacuum during the cosmic QCD transition~\cite{Iso:2017uuu} at $\Tqcd \sim \mathcal{O}(100)\,\MeV$, where quark condensation takes place, $\langle q\Bar{q}\rangle \neq 0$. 
This generates a QCD-scale Higgs vev through the Yukawa couplings, $\vhqcd \sim \langle t\bar{t}\rangle^\frac{1}{3} \sim \mathcal{O}(100)\,\mathrm{MeV}$~\cite{Iso:2017uuu,vonHarling:2017yew,Sagunski:2023ynd}.
Classical scale invariance is broken via the portal term in eq.~\eqref{eq:VTree}, and the scalar mass parameter in~\eqref{eq:V_LO_3d} becomes
\begin{equation}\label{eq:scalar_mass_with_qcd}
    \mPhiThree^2 = \gbl^2 T^2 -\mQCD^2 \, ,
\end{equation}
where 
\begin{equation}\label{eq:QCD_induced_mass}
    \mQCD^2 = \frac{\lamp}{2} \vhqcd^2 \, .
\end{equation}
Hence, the negative QCD-induced mass parameter competes against the positive thermal mass.
This defines a temperature where the thermal barrier vanishes,
\begin{equation}
    \Troll \approx \sqrt{\frac{\lamp}{2}}\frac{\vhqcd}{\gbl} \, .
\end{equation}
If the tunneling rate of $\varphi$ becomes sufficiently large before $\Troll$, the Universe escapes supercooling through a QCD-accelerated FOPT~\cite{Iso:2017uuu,vonHarling:2017yew,Sagunski:2023ynd}.

\begin{figure}
    \centering
    \includegraphics[width=\linewidth]{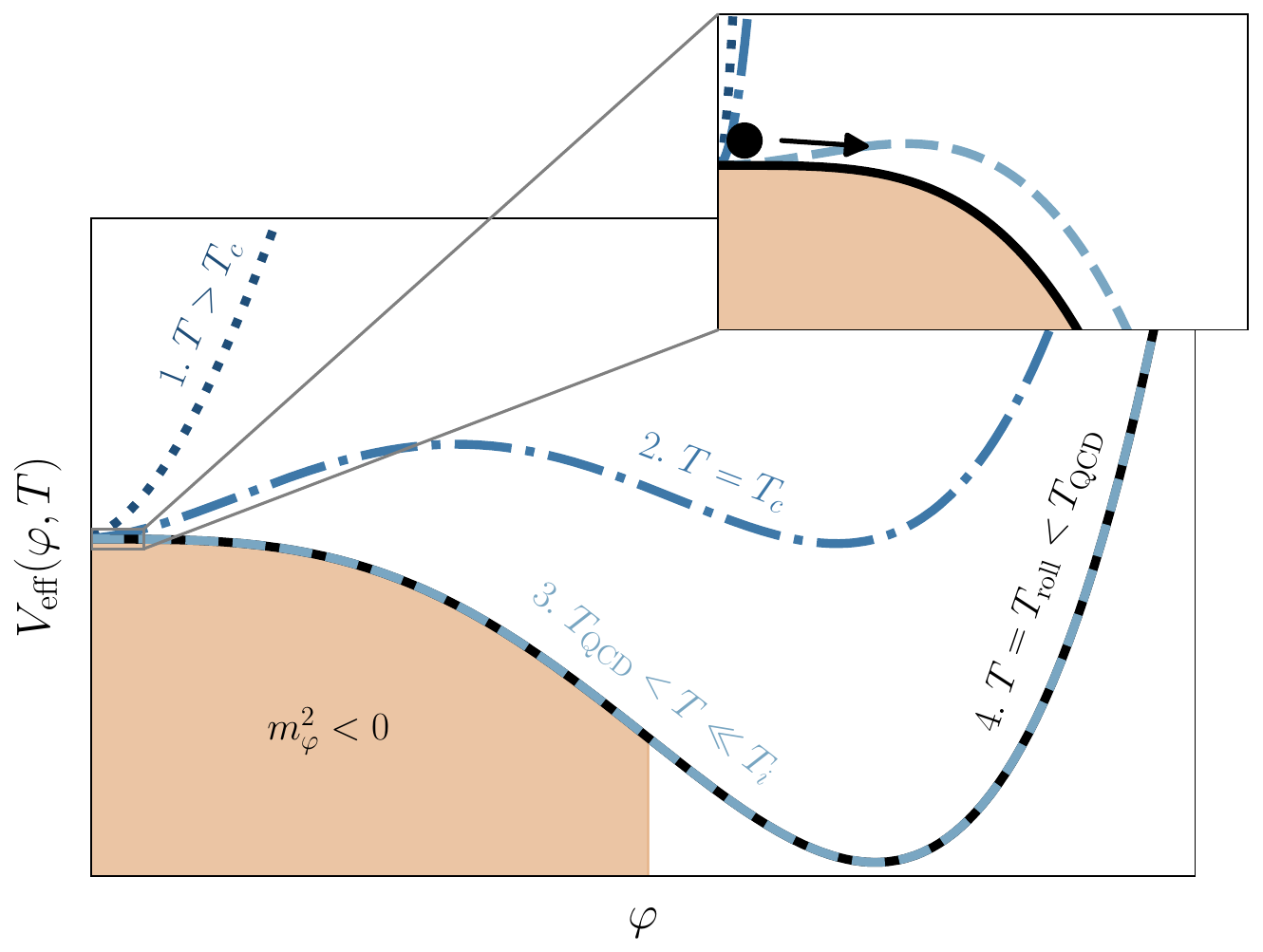}
    \caption{Schematic visualization of the mechanism: 1. The false minimum is stable and tunneling is prohibited. 2. A second minimum forms as the temperature decreases. 3. Tunneling is suppressed and the $\UBL$ scalar field is trapped at the origin since the thermal barrier persists due to classical scale invariance. The false vacuum energy dominates over the radiation bath and the Universe undergoes thermal inflation. 4. The cosmic QCD transition cancels the thermal barrier, the scalar starts rolling, and tachyonic preheating starts.}
    \label{fig:illustration}
\end{figure}

If, on the other hand, the tunneling rate remains small, bubble percolation is suppressed as the thermal barrier vanishes at $\Troll$.
Then, the only way to exit from thermal inflation is through classical rolling.
See ref.~\cite{Schmitt:2024pby} for details on how to determine the parameter space where bubble percolation fails.
Figure~\ref{fig:illustration} illustrates the different stages of the mechanism.
In the following, we briefly discuss the dynamics from the onset of the tachyonic transition.

Let us first consider the equation of motion of the scalar field in the supercooled Universe,
\begin{equation} \label{eq:scalar_eom}
    \Ddot{\varphi} - \frac{1}{a^2} \boldsymbol{\nabla}^2 \varphi + 3 H \Dot{\varphi} + \frac{\partial \Veff(\varphi,T)}{\partial\varphi} = 0 \, .
\end{equation}
Here, $a$ is the scale factor, $H$ the Hubble parameter, and dots denote derivatives with respect to cosmic time.
In the regime of extreme supercooling where the QCD-induced mass term dominates eq.~\eqref{eq:scalar_mass_with_qcd}, thermal contributions can safely be neglected, such that the renormalization group~(RG)-improved effective potential is well approximated by
\begin{equation}\label{eq:Veff_CW}
    \Veff(\varphi) = \frac{\lamphi(\bar{\mu})}{4} \varphi^4 - \frac{\lamp(\bar{\mu})}{4} \vhqcd^2 \varphi^2 + \Vcw(\varphi,\bar{\mu}) \, ,
\end{equation}
where the Coleman-Weinberg term is~\cite{Coleman:1973jx}
\begin{equation}
    \Vcw(\varphi,\bar{\mu}) = \frac{3}{64 \pi^2}  \mZPrime(\varphi)^4  \left[\log\left(\frac{\mZPrime(\varphi)^2}{\bar{\mu}^2}\right) - \frac{5}{6} \right] \, .
\end{equation}
The field-dependent RG scale is set to the largest mass scale of the theory,~$\bar{\mu} = \mZPrime(\varphi)$.

In the absence of nucleating bubbles, the scalar field configuration initially remains homogeneous until $\Troll$, such that we can decompose
\begin{equation} \label{eq:field_decomposition}
    \varphi(\boldsymbol{x},t) = \varphi(t) + \delta \varphi(\boldsymbol{x},t) \, .
\end{equation}
Here, $\varphi(t)$ denotes the homogeneous background mode, and the fluctuations are expressed by
\begin{equation} \label{eq:fluctuation_decomposition}
    \delta \varphi(\boldsymbol{x},t) = \int \frac{{\rm d}^3k}{(2\pi)^{3}} a_k u_{k}(t) \exp(i\boldsymbol{k}\boldsymbol{x}) + \mathrm{h.c.}\, ,
\end{equation}
where $a_k^\dagger$, $a_k$ are creation and annihilation operators.
At the linear level, the system is described by two coupled equations of motion.
The Fourier-space fluctuation equation reads
\begin{equation}\label{eq:fluctuation_eom}
    \Ddot{u}_{k} + 3 H \Dot{u}_{k} + \left( \frac{k^2}{a^2} + \frac{\partial^2 \Veff(\varphi)}{\partial \varphi^2}\right) u_{k} = 0 \, ,
\end{equation}
expressed through the scalar mode functions $u_k$.
At temperatures $T < \Troll$, the dispersion relation around the origin of field space becomes~(cf.~eq.~\eqref{eq:scalar_mass_with_qcd})
\begin{equation}\label{eq:omega_k_QCD}
    \omega_k^2 = \frac{k^2}{a^2} - \mQCD^2 \, .
\end{equation}
For modes with physical wavenumber $k_\rmi{phys}^2 = 
(k/a)^2 < \mQCD^2$, we obtain $\omega_k^2 < 0$.
In this regime, solutions of eq.~\eqref{eq:fluctuation_eom} change from an oscillating behavior, $u_k \propto \exp(-i\omega_k t)$, to exponential growth,
\begin{equation}
    u_k \propto \exp(|\omega_k| t) \sim \exp(\mQCD t)\,.
\end{equation}
This corresponds to a \textit{tachyonic resonance}.
Both the width of the instability band and the peak scale are dictated by the QCD-induced mass term $\mQCD$.
In terms of the model parameters, we have
\begin{equation}\label{eq:kpeak_phys}
    k_\rmi{peak}^\rmi{phys} =  
    \mQCD \approx 2 \times 10^{-5} \gbl \left(\frac{10^6\,\mathrm{GeV}}{\mZPrime}\right) \, \GeV \, .
\end{equation}
As the scalar field starts to roll, fluctuations of size $R_\star \sim \mQCD^{-1}$ are exponentially amplified from the supercooled thermal bath.
This quickly ends thermal inflation and preheats the Universe.
In a large parameter space we have $\mQCD \gtrsim H$, i.e., the fluctuation scale becomes of the order of the Hubble horizon.
Then, sizable stochastic GWs are produced through the tachyonic resonance~\cite{Dufaux:2007pt,Dufaux:2008dn}.

In~\cite{Schmitt:2024pby}, the peak frequency and amplitude of the GW signal were estimated based on a linearized analysis.
In the following, we refine these predictions via classical lattice simulations, as the system quickly becomes non-linear.
This provides us with insights into the spectral shape, allowing for conclusions on the detectability of our mechanism, and indicates the differences to a more conventional FOPT-induced exit from supercooling.

\paragraph*{\bf Gravitational-wave estimate.}
Before discussing in detail the results of our lattice simulations, let us first estimate the GW peak amplitude to obtain some intuition.
The Einstein equation for a spatial perturbation $h_{ij}$ in transverse-traceless~(TT) gauge reads
\begin{equation} \label{eq:linearized_einstein_eqs}
    \ddot{h}_{ij}(\boldsymbol{x},t) + 3 H \dot{h}_{ij}(\boldsymbol{x},t) - \frac{\boldsymbol{\nabla}^2}{a^2} h_{ij}(\boldsymbol{x},t) = \frac{2}{\MPl^2} \Pi_{ij}^\rmii{TT}(\boldsymbol{x},t) \, ,
\end{equation}
where $\Pi_{ij}^\rmii{TT}$ is the anisotropic stress of the source.
The energy density of an SGWB is~\cite{Caprini:2018mtu}
\begin{align}\label{eq:Omega_GW_def}
    \Omega_\rmii{GW}(f) &\equiv \frac{1}{\rho_\rmi{tot}} \frac{\mathrm{d} \rho_\rmii{GW}(f)}{\mathrm{d} \log f} \, ,\\[0.5em]\label{eq:rho_GW_def}
    \rho_\rmii{GW} &= T_\rmii{GW}^{00}= \frac{\MPl^2}{4} \langle \dot{h}_{ij}\dot{h}^{ij}\rangle \, .
\end{align}
Let us now consider a sub-horizon source, i.e., the characteristic physical length scale fulfills $R_\star < H^{-1}$, or conversely, the timescale $t_\star \sim (k_\star/a)^{-1}$ is less than a Hubble time, such that $k_\star/a > H$.
In this limit, eq.~\eqref{eq:linearized_einstein_eqs} becomes 
\begin{equation}
    \left(\frac{k_\star}{a}\right)^2 h_{ij} \sim \frac{2}{\MPl^2} \Pi_{ij} \, ,
\end{equation}
and~\cite{Binetruy:2012ze,Caprini:2007xq,Giblin:2014gra}
\begin{equation}
    \dot{h}_{ij} \sim \frac{2}{\MPl^2} \Pi_{ij} \frac{a}{k_\star} \, .
\end{equation}
Identifying the anisotropic stress with the available energy budget $\Pi_{ij} \sim \rho_\rmi{source}$, we combine eqs.~\eqref{eq:Omega_GW_def} and~\eqref{eq:rho_GW_def} to obtain 
\begin{equation}\label{eq:SGWB_amplitude_estimate}
    \Omega_\rmii{GW} \sim \left(\frac{\rho_\rmi{source}}{\rho_\rmi{tot}}\right)^2 \left(\frac{a H}{k_\star}\right)^2 \sim \left(\frac{H}{\mQCD}\right)^2 \, .
\end{equation}
In the last step, we have used the fact that the rolling scalar dominates the energy budget of the Universe during supercooling, and assumed that an $\mathcal{O}(1)$ fraction of the total energy density is converted into gradients.
Furthermore, we have identified the characteristic scale as the QCD-induced mass term, $k_\star/a \sim \mQCD$, which defines the initial instability band, i.e., the modes that experience the largest enhancement.
Relation~\eqref{eq:SGWB_amplitude_estimate} is well-known in tachyonic preheating models. 
Nevertheless, it lacks numerical pre-factors and the exact spectral shape, which are both model-dependent.
These features can only be determined on the lattice. 

From eq.~\eqref{eq:SGWB_amplitude_estimate} it becomes clear why typical polynomial symmetry-breaking potentials cannot produce sizable GWs via our mechanism.
In polynomial potentials, the negative symmetry-breaking mass term is connected to the characteristic temperature scale, $|\mu| \sim T$, while the Hubble parameter reads $H~\sim~T^2/\MPl$.
The amplified fluctuations are hence very deep inside the horizon, generating small gradients and therefore negligible, Planck-suppressed GW signals, $\Omega_\rmii{GW} \sim \left(T/\MPl\right)^2$.
In our model, classical scale invariance is much more mildly broken by QCD, leading to $\mQCD \sim H$ in a large parameter space.
This makes our mechanism a unique feature of quasi-conformal dynamics in the early Universe, which naturally give rise extremely flat potentials.

\section{Lattice study of the tachyonic transition}\label{sec:numerics}
Let us now discuss in detail our numerical study of the tachyonic PT. 
This comprises our lattice setup, the initial conditions, and the characteristics of the GW spectrum. 
\paragraph*{\bf Lattice setup.}
In the following, we outline our approach to solve the scalar-field dynamics using the \texttt{CosmoLattice} software~\cite{Figueroa:2020rrl,Figueroa:2021yhd,Figueroa:2023xmq,Baeza-Ballesteros:2025tme}.
We first address the issue we face when trying to implement strong supercooling on the lattice: the huge hierarchy of scales.

The Hubble scale in the regime of extreme supercooling reads~(cf.~eq.~\eqref{eq:Veff_CW})
\begin{equation} \label{eq:Hubble}
    H \approx \left(\frac{\Veff(0)}{3 \MPl^2}\right)^\frac{1}{2} \approx \left(\frac{1}{128 \pi^2}\right)^\frac{1}{2} \frac{\mZPrime^2}{\MPl}\ \, .
\end{equation}
Next, we have the QCD-induced effective mass term~\eqref{eq:QCD_induced_mass}, which determines the peak momentum scale of the tachyonic resonance~\eqref{eq:kpeak_phys}.
The scalar mass in the true vacuum, on the other hand, is
\begin{equation}
    m_\varphi = \left(\frac{\partial^2 \Veff}{\partial \varphi^2}\Bigr|_{\varphi =v_\varphi}\right)^\frac{1}{2}\approx 0.4 \gbl \mZPrime \, ,
\end{equation}
evaluated at $\vphi = \mZPrime/(2\gbl)$.
Therefore, we encounter a hierarchy 
\begin{equation}
    H \lesssim \mQCD \ll m_\varphi \lesssim \vphi \, .
\end{equation}
To quantify the scale separation, we introduce the mass ratio
\begin{equation}\label{eq:r_CSI}
    r_\rmii{CSI} = \biggr| \frac{m_\varphi}{\mQCD} \biggr| \simeq 0.02 \left(\frac{\mZPrime}{\mathrm{GeV}}\right)^2 \gg 1 \, .
\end{equation}
For typical model parameters $\mZPrime \sim \mathcal{O}(10^6)\,\GeV$, we obtain a mass scale separation of ten orders of magnitude.
Therefore, it is numerically impossible to resolve both the infrared and ultraviolet scales simultaneously.

We assume, motivated by eq.~\eqref{eq:SGWB_amplitude_estimate}, that the GW spectrum is determined by the infrared properties of the effective potential.
Hence we introduce a Mexican-hat surrogate potential to be used in the lattice simulations, 
\begin{equation}\label{eq:V_sim}
    V_\rmi{sim}(\varphi) = -\frac{\mu^2}{2} \varphi^2 + \frac{\lambda}{4}\varphi^4 + V_0 \, ,
\end{equation}
where $V_0 = \mu^4/(4\lambda)$ shifts the potential such that $V_\rmi{sim}(v_\varphi) = 0$.
The true minimum of the surrogate potential sits at
\begin{equation}
    v_\varphi = \frac{\mu}{\sqrt{\lambda}} \, .
\end{equation}
The crucial quantity that determines the GW amplitude is the curvature of the effective potential around the origin.
With eq.~\eqref{eq:V_sim} and $H_\rmi{sim}^2 = V_\rmi{sim}/(3\MPl^2)$, we have
\begin{equation}\label{eq:mu_over_H_mexican_hat}
    \left(\frac{\mu}{H}\right)_\rmi{sim} = (12\lambda)^\frac{1}{2} \frac{\MPl}{\mu} \, .
\end{equation}
In this way, we can tune $\mu$ and $\lambda$ to obtain the desired IR properties of the potential, while shifting the vev at smaller field values to enable efficient simulations.\footnote{We have explicitly checked that the position of the vev does not affect the final GW spectrum, i.e., only the IR properties set by $\muHsim$ determine the spectrum.}
This approach has the additional advantage that we do not have to run simulations for every point in the $\{\mZPrime,\gbl\}$ parameter space.
Instead, we can map our model parameters to the simulation via eqs.~\eqref{eq:QCD_induced_mass},~\eqref{eq:Hubble}, and~\eqref{eq:mu_over_H_mexican_hat}.
In particular, we find
\begin{equation}\label{eq:mQCD_over_H}
    \frac{\mQCD}{H} = \sqrt{512} \pi \gbl \frac{\MPl\,\mu_{h,\rmii{SM}}  \vhqcd}{\mZPrime^3} \, ,
\end{equation}
which is matched to eq.~\eqref{eq:mu_over_H_mexican_hat}.
Note that relation~\eqref{eq:mQCD_over_H} omits the running of the model parameters. 
For our final results, we therefore determine $\mQCD/H$ numerically.
While our simplified simulation setup reproduces the IR dynamics, the ratio of the scalar mass in the true and false vacuum is fixed to
\begin{equation}\label{eq:r_sim}
    r_\rmi{sim} \equiv \sqrt{2} \, .
\end{equation}
This already indicates a limitation of our approach which should in particular affect the late-time non-linear dynamics.
This is discussed in more detail in sec.~\ref{sec:limitations}.

In the following, we run benchmark lattice simulations for different values of $\muHsim$, extract the characteristics of the GW signal, and then map the numerics to the CSI $\UBL$ model to identify the accessible parameter space.

\begin{figure}[t]
    \centering
    \includegraphics[width=\linewidth]{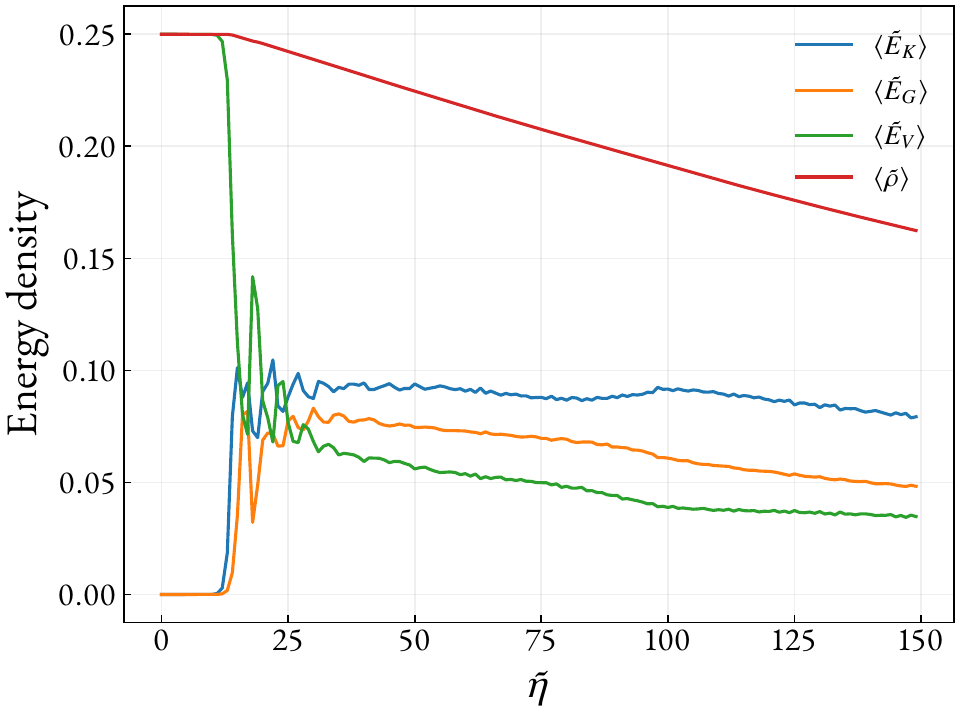}
    \caption{Lattice-averaged energy densities during the simulation. The color coding indicates total~(red), kinetic~(blue), gradient~(orange), and potential energy~(green). Initially, the field rolls slowly, i.e., shows an approximately constant energy density. Tachyonic growth quickly converts a large fraction of the initial potential energy density into spatial gradients, which persist as the system becomes fully non-linear.}
    \label{fig:avrg_energies}
\end{figure}

\paragraph*{\bf Initial conditions.} Let us first discuss the initial conditions of the scalar field.
Our goal is to simulate the classical scalar field dynamics after the thermal barrier is removed by QCD effects at $\Troll$.
Both the temperature $\Troll$ and the field value where the evolution becomes classical $\varphi_\rmi{cl}$ are model-parameter dependent.
Consequently, for each pair $\{\gbl,\mZPrime\}$, one would in principle first need to simulate the dynamics of the scalar field during the preceding thermal inflation period. 
In practice, however, the precise initial conditions have a negligible impact on our results.
First, during preheating the unstable modes grow by orders of magnitude, rendering the subsequent dynamics largely insensitive to the exact initial state~(see also appendix~\ref{app:mu}).
Second, throughout the entire model parameter space, $\varphi_\rmi{cl}$ lies very close to the origin of the effective potential, where the scalar mass is constant $m_\varphi = \mQCD$.
Therefore, the growth rate of the unstable modes is also effectively constant and the results become insensitive to where classical rolling starts.

In the simplified simulation setup described in the previous paragraph, we hence choose Bunch--Davies initial conditions for the scalar fluctuations.
In addition, the homogeneous mode is initialized at the origin, without specifying the precise value of $\varphi_\rmi{cl}$.
Nevertheless, it would be interesting to investigate the impact of the full inflationary evolution on the initial conditions of our lattice simulations.
This is left for future work.

\paragraph*{\bf Scalar field dynamics.} 
Employing the surrogate potential~\eqref{eq:V_sim} for a varying ratio $\muHsim$, we run several benchmark simulations using \texttt{CosmoLattice}~\cite{Figueroa:2020rrl,Figueroa:2021yhd,Figueroa:2023xmq,Baeza-Ballesteros:2025tme,Baeza-Ballesteros:2026uao}.
In our main simulations, we use $N^3 = 512^3$ lattice points; see appendix~\ref{app:convergence} for a discussion of the lattice resolution.
First, we briefly discuss the scalar field dynamics using the $\muHsim = 10^3$ simulation as a benchmark.

Figure~\ref{fig:avrg_energies} shows the evolution of the respective energy densities in system units $\tilde{\rho} = \rho/(\mu^2 \vphi^2)$, averaged over the entire simulation volume, as a function of the simulation time $\tilde{\eta} = \mu t$.
Here, the red curve denotes the total energy density, composed of kinetic~(blue), gradient~(orange), and potential energy~(green).
Initially, the field rolls slowly in the flat part of the effective potential around the origin, i.e., the total energy density is approximately constant.
As the field picks up kinetic energy and rolls towards larger field values, tachyonic growth quickly generates a substantial amount of gradient energy, indicating the appearance of a spatial structure.
This renders the system completely non-linear already before the onset of oscillations about the true minimum.
As the field eventually oscillates around the true minimum, cosmological redshift decreases the total energy density.
Since these oscillations are no longer coherent across the whole lattice, a substantial fraction of the energy remains stored in spatial
gradients rather than returning to a homogeneous condensate.

\begin{figure}[t]
    \centering
    \includegraphics[width=\linewidth]{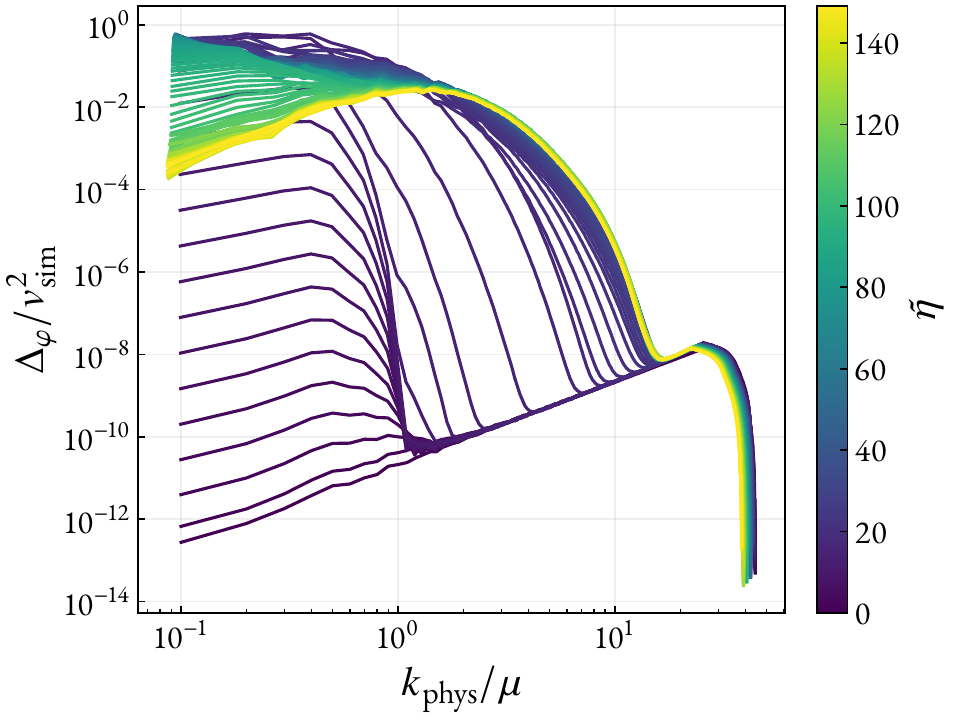}
    \caption{Scalar power spectrum normalized to the vev, as a function of physical wavenumber divided by the initial growth rate, $k_\mathrm{phys}/\mu$. The colors indicate simulation time. Tachyonic growth quickly generates $\mathcal{O}(1)$ fluctuations in the IR where the growth rate is maximal, which later shift to larger wavenumbers due to non-linear effects. The peak in the UV is generated by the initial conditions and is hence not physical.}
    \label{fig:power_spec}
\end{figure}

Figure~\ref{fig:power_spec} shows the scalar power spectrum normalized to the field vev, as a function of $k_\mathrm{phys}/\mu$. The color coding indicates simulation time.
We observe that the tachyonic resonance rapidly amplifies scalar fluctuations in the IR at $k_\mathrm{phys} \sim 10^{-1}\mu$, where the growth rate~\eqref{eq:omega_k_QCD} is maximal. 
Tachyonic growth becomes progressively weaker towards $k_\mathrm{phys} \sim \mu$,
where the tachyonic growth rate vanishes and the power spectrum shows a steep decline.
As the simulation progresses and tachyonic growth has saturated since the field has moved away from the regime of negative curvature, power is redistributed to larger wavenumbers, shifting the IR peak to $k_\mathrm{phys} \sim \mu$.
This leads to a mild decrease of power in the initial tachyonic band.
In addition, we observe a peak in the UV, which is clearly generated through the initial conditions, and hence considered unphysical. 
This peak is further discussed in appendix~\ref{app:mu}.

\begin{figure}
    \centering
    \includegraphics[width=\linewidth]{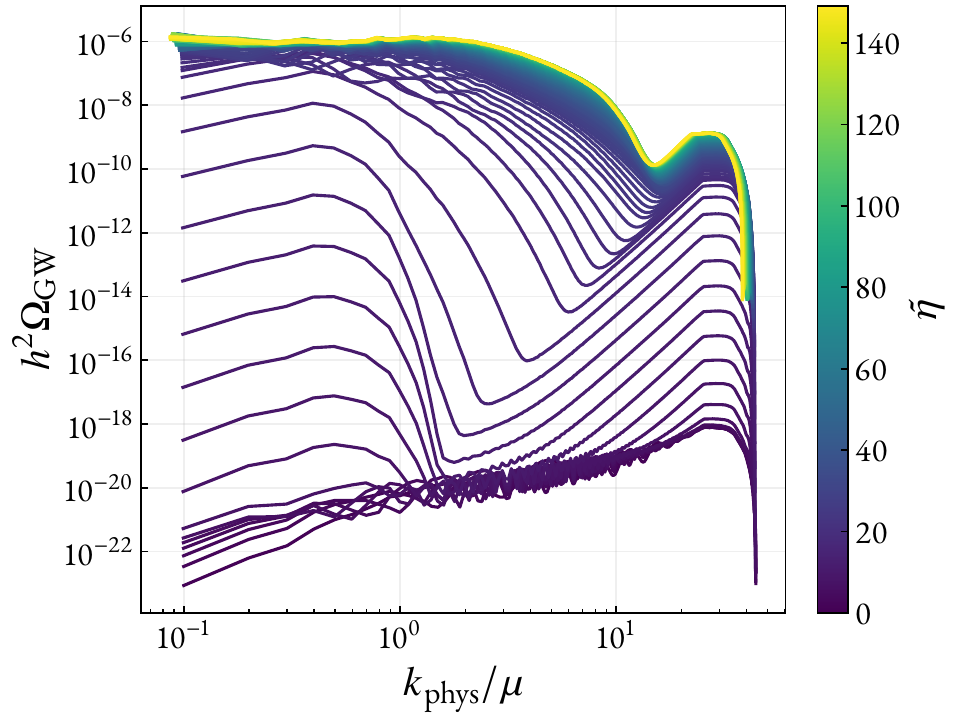}
    \caption{GW spectra during the simulation for the benchmark $\muHsim = 10^3$. The color coding indicates simulation time. Initially, the GW amplitude is negligible. As the scalar rolls, tachyonic modes are amplified and produce a pronounced peak in the IR around $k_\rmi{phys} = \mu$. The UV peak is related to the initial conditions and the UV cutoff, and hence considered unphysical~(see appendix~\ref{app:mu}).}
    \label{fig:GW_spec_num}
\end{figure}

\begin{figure}
    \centering
    \includegraphics[width=\linewidth]{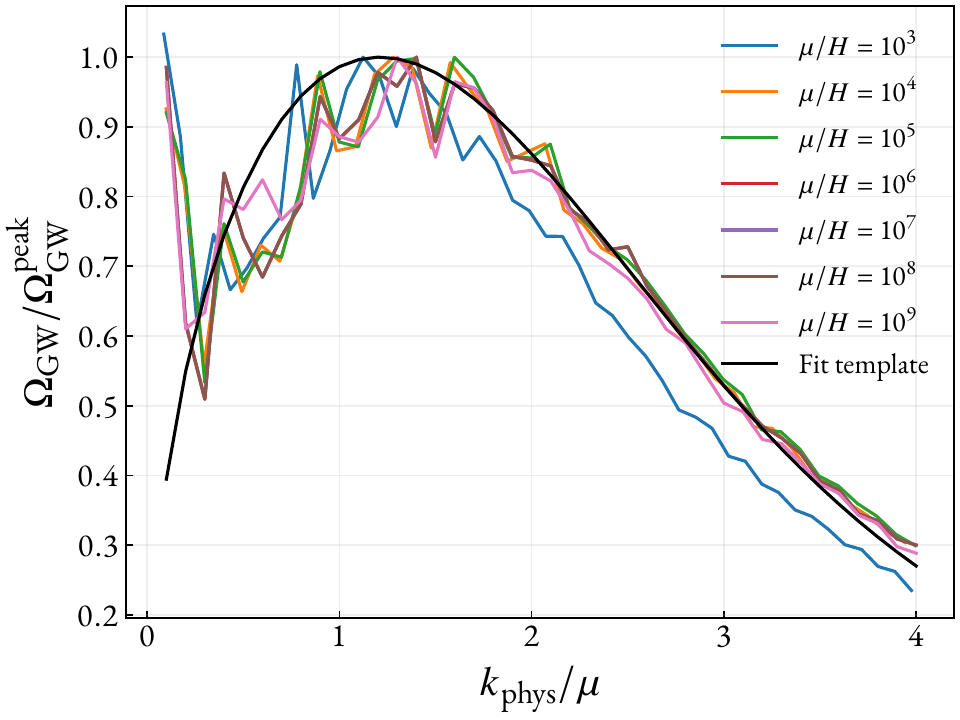}
    \caption{GW spectra normalized to their peak amplitude as a function of physical wavenumber divided by the characteristic growth rate, $k_\rmi{phys}/\mu$. The color coding indicates a variation of $\muHsim$, while the black line corresponds to our best-fit template. The spectral shape is independent of $\muHsim$, i.e., the best-fit template matches the entire simulation ensemble.}
    \label{fig:GW_spec_all_mu}
\end{figure}

\paragraph*{\bf Gravitational-wave signal.} 
From the benchmark simulations, we extract the GW signals, study their characteristics and construct a fit template, which can then be used to efficiently analyze the entire CSI $\UBL$ model parameter space.

Figure~\ref{fig:GW_spec_num} shows the evolution of the GW signal during the benchmark simulation using $\muHsim = 10^3$, where the color coding again indicates simulation time in system units $\tilde{\eta}$.
Initially, the GW amplitude is negligible.
As the tachyonic modes start growing, large anisotropies are produced that generate a sizable SGWB.
Clearly, we observe that the spectrum is peaked around $k_\rmi{phys} = \mu$, which is expected since the curvature of the potential determines the initial instability band.
Due to non-linear rescatterings, the peak is slightly shifted from $\mu$.
Notably, there is a second peak in the UV.
This peak can be attributed to the modified initial conditions under a variation of $\{\mu,\lambda\}$ and the reduced Nyquist momentum for larger $\mu$~(see appendix~\ref{app:mu}).
Therefore, we consider the UV peak unphysical and only study the IR behavior of the signal in the following.

To efficiently explore the entire CSI $\UBL$ parameter space~(see sec.~\ref{sec:obs_prospects}), we introduce a fit template for the GW signal, inspired by earlier work on tachyonic particle production~\cite{Machado:2018nqk,Machado:2019xuc,Madge:2021abk,Gerlach:2025fkr,Gerlach:2026sga}:
\begin{equation}\label{eq:GW_fit}
\begin{split}
    h^2 \Omega_{\rmii{GW},\star}^\rmi{fit}(f) = \mathcal{A} \left(\frac{H}{\mu}\right)^s_\rmi{sim} S(\kappa,\kappa_p,\gamma,p) \, , 
\end{split}
\end{equation}
where
\begin{equation}
    S(\kappa,\kappa_p,\gamma,p) = \frac{1}{\mathcal{N}} \frac{x^p}{1 + x^p \exp\left(\gamma\left(x - 1\right)\right)} 
\end{equation}
describes the spectral shape.
Here, we have used the peak scaling identified in eq.~\eqref{eq:SGWB_amplitude_estimate}, and defined $\kappa \equiv k_\mathrm{phys}/\mu$ and $x = \kappa/\kappa_s$.
The fit parameter $\mathcal{A}$ accounts for neglecting $\mathcal{O}(1)$ factors in eq.~\eqref{eq:SGWB_amplitude_estimate}, while $p$ and $\gamma$ determine the power-law growth in the IR and the exponential drop-off in the UV, respectively.\footnote{We have compared eq.~\eqref{eq:GW_fit} with a fit template using a power-law behavior in the UV~\cite{Madge:2023dxc}, however, find that an exponential drop is more suitable to our data.}
Note that the scale $\kappa_s$ is not an independent fit parameter.
Instead, we note that the peak of the unnormalized spectrum sits at
\begin{equation}
    x_m = \frac{p+1}{\gamma} W\left[\frac{\gamma}{p+1} \left(\frac{p}{\gamma} e^\gamma \right)^\frac{1}{p+1}\right] \, ,
\end{equation}
where $W$ is the principal branch of the Lambert $W$ function.
This fixes
\begin{equation}
    \kappa_s = \frac{\kappa_p}{x_m} \, .
\end{equation}
Then, the normalization reads
\begin{equation}
    \mathcal{N} = \frac{x_m^p}{1 + x_m^p \exp\left(\gamma(x_m - 1)\right)} \, ,
\end{equation}
such that $S(\kappa_p) = 1$ by construction.

{
\renewcommand{\arraystretch}{1.2}
\setlength{\tabcolsep}{10pt}
\begin{table}
\centering
\caption{Best-fit parameters for the fit template~\eqref{eq:GW_fit}.}
\label{tab:fit_parameters}
\begin{tabular}{|c|c|c|}
\hline
$\mathcal{A}$ & $s$ & $\kappa_p$  \\
\hline
$1.479 \pm 0.105$ & $2.004 \pm 0.005$ & $1.21 \pm 0.09$ \\
\hline
\end{tabular}
\begin{tabular}{|c|c|}
\hline
$\gamma$ & $p$ \\
\hline
$1.43 \pm 0.18$& $0.52 \pm 0.05$ \\
\hline
\end{tabular}
\end{table}
}

Details on the fit procedure are found in appendix~\ref{app:GW}. 
In the main body, we only summarize the resulting fit parameters in table~\ref{tab:fit_parameters}.
Clearly, the simulations reproduce the expected $\Omega_\rmii{GW} \propto (H/\mu)^2$ scaling.
In addition, the amplitude fit factor is $\mathcal{A} \sim \mathcal{O}(1)$ for the surrogate potential, i.e., exceeds the estimated efficiency factors in~\cite{Schmitt:2024pby} where an upper value of $\mathcal{A} = 0.1$ was assumed.\footnote{As discussed in Sec.~\ref{sec:limitations}, preliminary simulations at larger mass ratio $r$ indicate a reduction of $\mathcal{A}$.}
We expect that $\mathcal{A}$ decreases as the source approaches the horizon, $\muHsim \to 1$. 
To study this regime, additional simulations at small $\muHsim$ are required. 
Note that this would not change our conclusions, since we are mainly interested in the lower detection limit~(see~sec.~\ref{sec:obs_prospects}), which is in most cases well within the range of our simulations.

Figure~\ref{fig:GW_spec_all_mu} shows our simulated GW spectra using $10^3 \leq \muHsim \leq 10^9$, normalized to their respective peak amplitudes, as a function of the physical wavenumber divided by the initial growth rate $k_\rmi{phys}/\mu$.
First, we note that the spectral shape is invariant under a change of $\muHsim$. 
This confirms our analytic result from sec.~\ref{sec:supercooled_universe}, where we demonstrated that $\muHsim$ only sets the overall amplitude.
The spectral shape hence is well described by our best-fit spectrum~(black line) throughout the entire simulation dataset.
Therefore, we conclude that we can safely use our fit template for phenomenology in the next section.

\begin{figure}
    \centering
    \includegraphics[width=\linewidth]{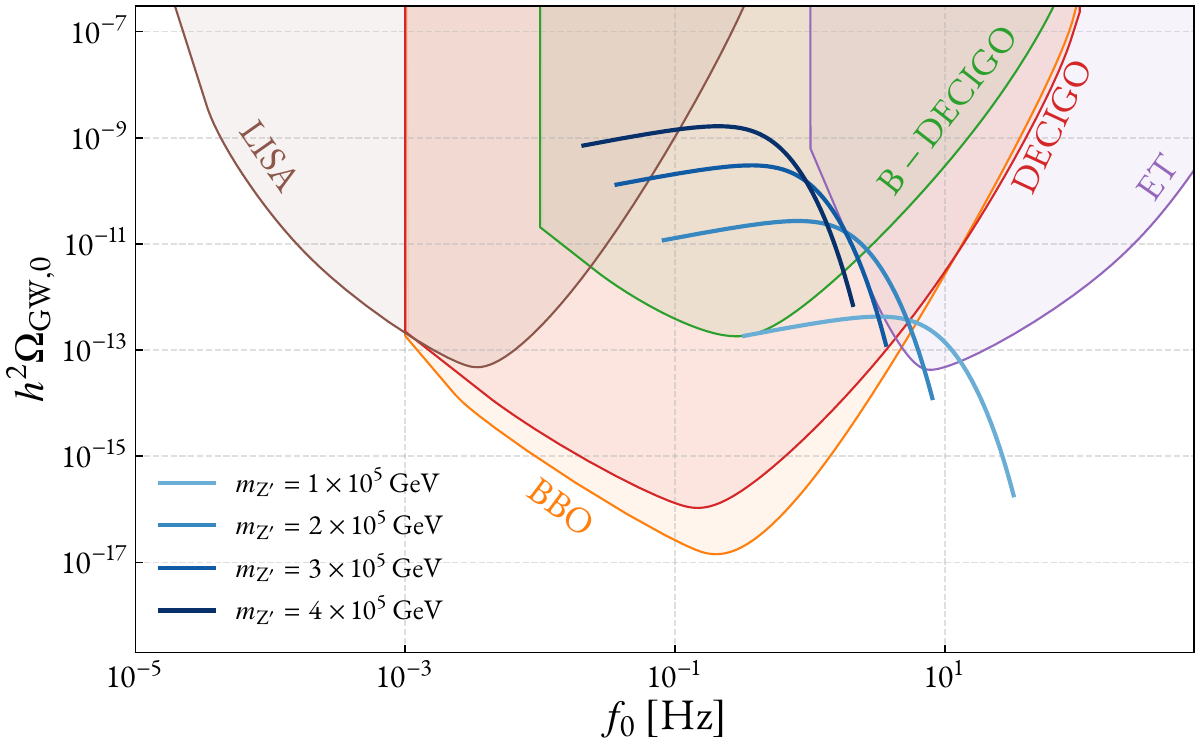}
    \caption{Benchmark GW spectra today for $\gbl = 10^{-2}$ and varying $\mZPrime$. The color-shaded regions correspond to the power-law integrated sensitivity curves of several future observatories. Increasing the $Z'$ mass shifts the unstable fluctuations towards larger scales, corresponding to larger GW amplitudes and smaller frequencies.}
    \label{fig:spectra_today}
\end{figure}

Lastly, let us note that the fit reveals a power-law dependence consistent with $\Omega_\rmii{GW}\propto k^\frac{1}{2}$ in the IR.
In contrast, recent simulations of strongly supercooled FOPTs~\cite{Lewicki:2025hxg} report $\Omega_\rmii{GW}^\rmii{FOPT} \propto k^2$ on large scales.
Since the predicted signals are generally strong, model parameter reconstruction at future observatories such as LISA is accurate~\cite{Lewicki:2024xan,Caprini:2024hue,Kierkla:2026bnm}.
Hence, the modified slope may provide a path to discriminate a tachyonic transition from a more conventional FOPT.
Conclusive statements, however, require further simulations using larger boxes, since the IR slope is extracted close to the infrared cutoff of our lattice (see Sec.~\ref{sec:limitations}), increased mass ratio $r$, and a dedicated model parameter reconstruction, which is beyond the scope of this work.

\section{Observational prospects} \label{sec:obs_prospects}
We extrapolate our results obtained in the previous section using the surrogate potential to illustrate the observational prospects of the QCD-sourced tachyonic PT in the CSI $\UBL$ model and update the predictions from~\cite{Schmitt:2024pby}.
To this end, we redshift the GW signal~\cite{Caprini:2018mtu,Kamionkowski:1993fg}
\begin{align}
    h^2 \Omega_{\rmii{GW},0}(f) &= 1.67\times 10^{-5} \left(\frac{100}{g_\star}\right)^\frac{1}{3} \Omega_{\rmii{GW},\star}^\rmi{fit}(f) \, ,\\[0.5em]
    f_0 &= 2.6 \times 10^{-8} \frac{k_\star}{a_\star H_\mathrm{rh}} \frac{T_\mathrm{rh}}{\mathrm{GeV}} \left(\frac{g_\star}{100}\right)^\frac{1}{6}\,\mathrm{Hz} \, .
\end{align}
Note that we assume instantaneous reheating,\footnote{In~\cite{Schmitt:2024pby}, we assumed a matter-dominated period after the tachyonic transition. However, it was shown that when evaluating the decay rate $\varphi \to hh$ at the relevant physical scale $\mu = m_\varphi$, reheating is significantly faster~\cite{Mojahed:2025umd,Kuss:2026hnr}. Nevertheless, it would still be interesting to study the impact of a potential matter-domination period. This requires a dedicated study of the equation of state in the presence of large gradients~\cite{Mansour:2026sdx}, which is beyond the scope of this work.} i.e. we require the produced scalar fluctuations to quickly decay into the SM as the field oscillates about the true minimum.
We then obtain $\TRH$ by numerically solving
\begin{equation}
    \frac{\pi^2}{30} g_\star \TRH^4 = \Delta \Veff \, ,
\end{equation}
where $\Veff$ is given by eq.~\eqref{eq:Veff_CW} and $g_\star = 106.75$ for our range of $\mZPrime$ values.
The Hubble parameter after reheating reads 
\begin{equation}
    H_\rmi{rh} = \sqrt{\frac{\Delta \Veff}{3\MPl^2}} \, ,
\end{equation}
with 
\begin{equation}
    \Delta \Veff \simeq \frac{3}{128\pi^2} \mZPrime^4 \, .
\end{equation}

\begin{figure*}[ht]
    \centering
    \includegraphics[width=0.8\linewidth]{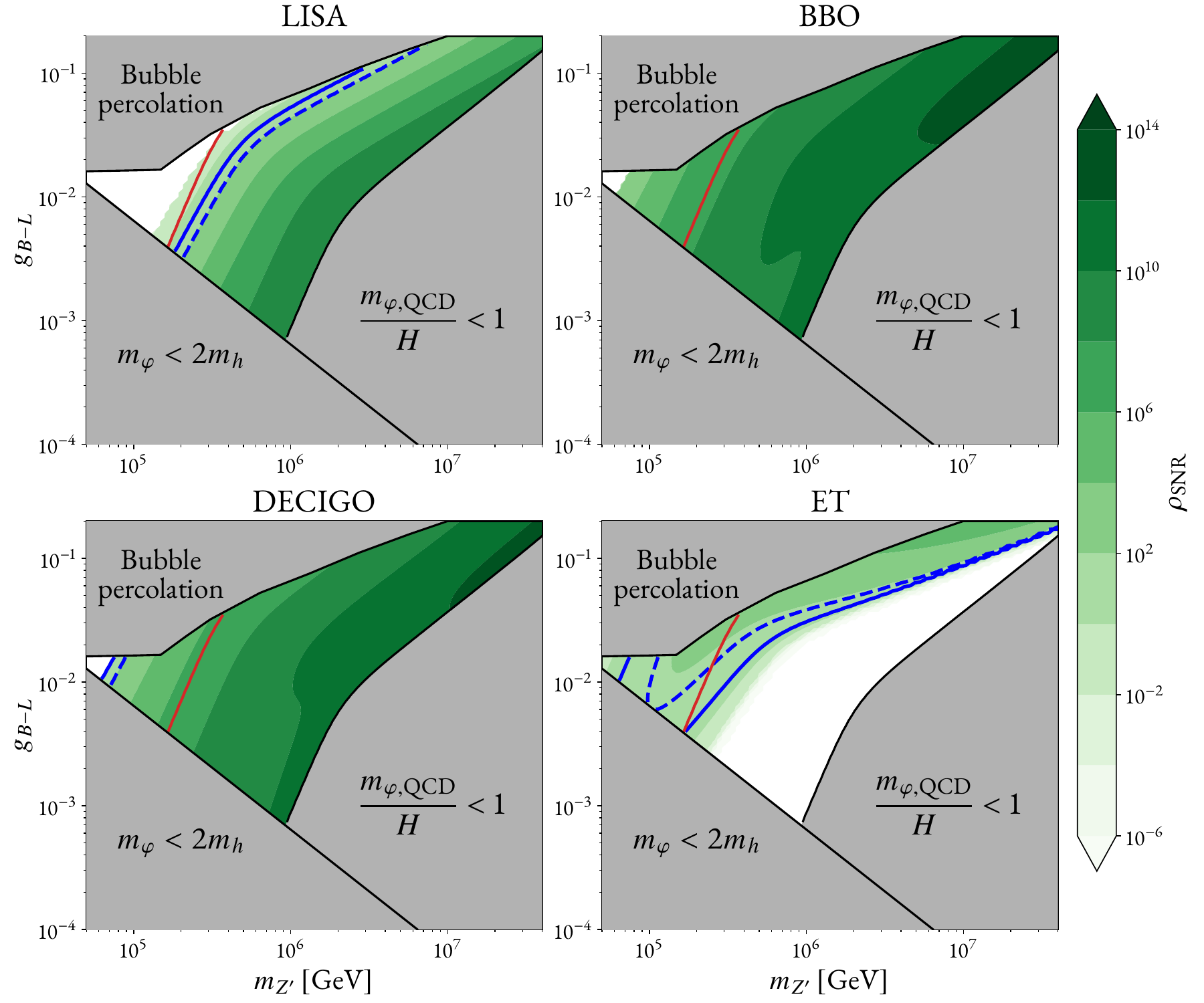}
    \caption{Projected observational prospects of the tachyonic phase transition in the CSI $\UBL$ model in the $\mZPrime-\gbl$ parameter space, extrapolated from our lattice results using the surrogate potential. Different panels correspond to the future observatories LISA~\cite{2017arXiv170200786A,LISACosmologyWorkingGroup:2022jok}, BBO~\cite{Crowder:2005nr}, DECIGO~\cite{Seto:2001qf,Sato:2017dkf,Kawamura:2020pcg}, and ET~\cite{Punturo:2010zz}. The green colour coding indicates the SNR, with the solid blue lines marking the lower detection limits for the fitted efficiency factor $\mathcal{A}=1.479$. The dashed blue lines indicate the corresponding detection limits assuming an efficiency factor suppressed by one order of magnitude, $\mathcal{A}=0.1479$, illustrating the impact of the systematic uncertainty discussed in Sec.~\ref{sec:limitations}. The red line shows the minimal value $\muHsim$ directly probed by the simulations. The gray regions correspond to bounds from efficient bubble percolation, reheating, and inefficient tachyonic growth. Remarkably, almost the entire model parameter space is falsifiable by GW observatories. BBO and DECIGO individually cover the entire viable region, while the combination of LISA and ET also provides coverage of the entire model parameter space, complementing the great discovery potential of the FOPT-driven region at large gauge couplings~$\gbl \gtrsim \mathcal{O}(0.1)$~\cite{Kierkla:2026bnm}. 
    }
    \label{fig:SNRs}
\end{figure*}

With these expressions, the matching relation~\eqref{eq:mQCD_over_H}, and the fit template~\eqref{eq:GW_fit}, we obtain an analytic estimate for the GW spectrum in the CSI $\UBL$ extended SM:
\begin{widetext}
\begin{align} \label{eq:Omega_GW0_final}
    h^2\Omega_{\rmii{GW},0}(f) &\simeq 2.31 \times 10^{-9} \left(\frac{100}{g_\star}\right)^\frac{1}{3}  \left(\frac{10^{-2}}{\gbl}\right)^2 \left(\frac{\mathrm{GeV}}{\vhqcd}\right)^2 \biggr(\frac{\mZPrime}{10^6\,\mathrm{GeV}}\biggr)^6 S(\kappa,\kappa_p,\gamma,p) \,,\\[.5em] \label{eq:f0_final}
    f_0 &\simeq 0.44 \left(\frac{100}{g_\star}\right)^{\frac{1}{12}} \biggr(\frac{\gbl}{10^{-2}} \biggr)\biggr(\frac{\vhqcd}{\mathrm{GeV}} \biggr)\left(\frac{10^6\,\mathrm{GeV}}{\mZPrime}\right)^2\,\mathrm{Hz}\,.
\end{align}
\end{widetext}
Interestingly, the peak frequency scales with the inverse square of the vector mass.
This is in contrast with the usual intuition that larger mass scales shift the GW signal to higher frequency, since the transition occurs at a higher temperature.
In our case, increasing $\mZPrime$ does increase $\TRH$ and $H_\rmi{rh}$, however, significantly decreases the ratio $\mQCD/H$~(cf.~eq.~\eqref{eq:mQCD_over_H}).
This shifts the unstable modes towards larger scales, i.e., smaller frequencies.

Eqs.~\eqref{eq:Omega_GW0_final} and~\eqref{eq:f0_final} can be recast to any CSI model by computing $H/\mQCD$, $\TRH$, and $\Delta \Veff$ in terms of the model input.
Note again that these expressions neglect the running of the model parameters. 
For our final results, we include RG improvement, i.e., compute $f_0$ and $h^2\Omega_{\rmii{GW},0}$ numerically.
 
Figure~\ref{fig:spectra_today} shows several benchmark GW spectra today, fixing $\gbl = 10^{-2}$ and $\mZPrime \in \{1,2,3,4\} \times 10^{5}\,\mathrm{GeV}$.
The blue color coding indicates the $Z'$ mass, while the color-shaded regions show the power-law integrated sensitivity curves~\cite{Breitbach:2018ddu,Schmitz:2020syl} of the future observatories~ET~\cite{Punturo:2010zz}, BBO~\cite{Crowder:2005nr}, B--DECIGO~\cite{Isoyama:2018rjb}, DECIGO~\cite{Seto:2001qf,Sato:2017dkf,Kawamura:2020pcg}, and LISA~\cite{2017arXiv170200786A,LISACosmologyWorkingGroup:2022jok}.
All benchmarks are within the $10^{-2}\,\mathrm{Hz} - 10\,\mathrm{Hz}$ band, which is dictated by the allowed values of $Z'$ masses~\cite{Schmitt:2024pby}.
Larger $\mZPrime$ shifts the signal towards higher amplitudes and smaller frequencies, which is a consequence of the fluctuation scale approaching the horizon.

In fig.~\ref{fig:SNRs} we present an overview of the resulting $\mZPrime - \gbl$ model parameter space, updating our estimate from~\cite{Schmitt:2024pby}.
To this end, we compute the signal-to-noise ratios~(SNRs) in LISA, BBO, DECIGO, and ET, as indicated by the green color coding.\footnote{
  We neglect signal-induced noise, i.e. we evaluate the SNR in the weak-signal limit~\cite{Thrane:2013oya,Schmitz:2020syl}. This only reduces the nominal SNR
  of very loud signals and leaves the detection thresholds in
  fig.~\ref{fig:SNRs} unchanged.
}
We display three exclusion lines. 
In the bottom left, the decay channel $\varphi \to hh$ is kinematically forbidden, impeding reheating after the phase transition.
In the bottom right corner, the growth rate is smaller than the Hubble rate, preventing amplification of unstable scalar modes.
In the upper left corner, bubble percolation efficiently converts the Universe to the true vacuum before the onset of a tachyonic transition.
The red line indicates $\muHsim = 10^3$, the smallest value directly probed by the simulations.
The blue line follows the minimum SNR required to claim a detection, where we adopt the respective values from~\cite{Breitbach:2018ddu}.
In general, the mechanism shows excellent detection prospects.
The far-future proposals BBO and DECIGO are able to cover the entire model parameter space individually.
Remarkably, LISA will be sensitive to $Z'$ masses above $\sim 10^5\,\mathrm{GeV}$, while the remainder is probed by ET.
Therefore, we conclude that most of the parameter space will be falsifiable in the mid-term future by GW (non-)observations.
Our mechanism and our refined predictions hence complement the already highly promising detection prospects of CSI models for large $\gbl \gtrsim \mathcal{O}(0.1)$, where symmetry breaking is driven by a FOPT~\cite{Ellis:2020nnr,Sagunski:2023ynd,Kierkla:2026bnm}.
Lastly, note that our predictions are not exclusive to the CSI $\UBL$ SM extension, but also hold for different gauge groups.
Our fit template allows for a simple re-mapping of our results by computing $\mQCD/H$ in terms of the model parameters.

\section{Limitations}\label{sec:limitations}
Before concluding, let us discuss the limitations of our simulations.
First, the surrogate potential~\eqref{eq:V_sim} reproduces the tachyonic curvature of the physical potential in Hubble units, $\muHsim \leftrightarrow \mQCD/H$, but not its full logarithmic shape. In particular, it fixes the curvature ratio~\eqref{eq:r_sim} to $r_\rmi{sim} = \sqrt{2}$, whereas in the CSI $\UBL$ model $r_\rmii{CSI} \gg 1$.
For $r_\rmii{CSI} \gg 1$ the field develops structure on two widely separated scales: the instability scale $\mQCD^{-1}$ and the width $m_\varphi^{-1}$ of the interfaces between
regions that have and have not yet converted.
To test the sensitivity of our results to this second scale, we performed preliminary simulations using
\begin{equation}
  V(\varphi) = -\frac{\mu^2}{2}\varphi^2
  + \frac{\beta}{4}\varphi^4\left(\ln\left|\frac{\varphi}{v}\right| - \frac{1}{4}\right) + V_0\,,
\end{equation}
which satisfies $V''(0)=-\mu^2$ by construction and $V''(\varphi_{\rm min}) = r^2\mu^2$, at fixed $(\mu/H)_{\rm sim}=10^4$ and fixed initial-fluctuation normalization. 
Simulations over $2.5 \le r \le 40$ indicate an initial reduction of the efficiency factor to $\mathcal{A} \sim \mathcal{O}(0.1)$, which saturates for $r \gtrsim 20$.
To make conclusive statements, however, further computations with increased lattice resolution are required.
We hence stress that the extrapolation to the physical values $r \gg 1$ carries a residual uncertainty not captured by our analysis.
This would affect the  observational prospects, which is indicated by the dashed lines in fig.~\ref{fig:SNRs}.

Our simulations cover $10^3 \leq (\mu/H)_\mathrm{sim} \leq 10^9$, whereas the physical parameter space extends down to $m_{\varphi,\rm QCD}/H \simeq 1$, and the region with the largest signals lies at $m_{\varphi,\rm QCD}/H \lesssim 10^3$. 
There, the assumptions behind eq.~\eqref{eq:SGWB_amplitude_estimate} break down, as the characteristic scale approaches the horizon and Hubble friction affects the tachyonic growth.
As $\mQCD/H \to 1$, we therefore expect $\mathcal{A}$ to decrease from the value in table~\ref{tab:fit_parameters}.
However, this should not affect the final predictions in fig.~\ref{fig:SNRs}, since the lower detection thresholds are within the simulated parameter range, except in the case of LISA.
Simulations at $(\mu/H)_\mathrm{sim} \sim 10 - 10^2$, which require boxes comparable to the Hubble radius,
are left for future work.

Our IR cutoff $k_\rmii{IR} = 0.1\mu$ is placed only one decade below the spectral peak. 
While the peak amplitude is converged with respect to the box size at the percent level~(see appendix~\ref{app:convergence}), the IR power law $\Omega_{\rm GW}\propto k^{p}$ with $p\simeq 0.5$ is extracted from the few momentum
bins closest to $k_\rmii{IR}$, where finite-volume effects are largest.
Causality requires $\Omega_{\rm GW}\propto k^3$ on super-horizon scales, so the spectrum must steepen somewhere between $k_\rmii{IR}$ and $aH$; where this happens is not determined by our simulations. 
The infrared slope, and with it the prospect of distinguishing a tachyonic transition from a supercooled first-order phase transition through the spectral shape, should therefore be regarded as provisional until confirmed with larger boxes.

Finally, we evolve only the radial mode of $\Phi$ as a real scalar in vacuum, neglecting the non-adiabatic production of $Z'$ and Higgs quanta, and interactions with the residual plasma. 
We also assume instantaneous reheating; an intermediate matter-dominated phase~\cite{Mansour:2026sdx} would reduce the present-day amplitude and peak frequency.
We leave a study of these effects for future work.

\section{Conclusions}\label{sec:conclusions}
We have studied a supercooled tachyonic phase transition in the early Universe on the lattice.
Such a transition occurs in CSI models that dynamically generate the electroweak scale and naturally feature strong supercooling; here, we have chosen the $\UBL$ SM extension as a representative example.
If bubble percolation is inefficient, the exit from supercooling is driven by a tachyonic phase transition triggered via QCD chiral symmetry breaking.
This generates a unique GW background from the amplification of unstable scalar modes, which subsequently preheat the supercooled Universe.

This work is an extension of~\cite{Schmitt:2024pby}, where the mechanism was introduced and the GW background was estimated based on semi-analytic arguments and linearized numerics.
Lattice simulations now allow us to follow the non-linear dynamics, enabling us to make quantitative predictions.
We summarize our findings as follows:
\begin{itemize}
    \item Our simulations confirm the expected scaling
    $\Omega_\mathrm{GW}^\mathrm{peak} \propto \mathcal{A}\,(H/\mQCD)^2$. For the surrogate potential we find $\mathcal{A} \simeq 1.5$, while preliminary simulations at larger mass ratio $r$ indicate a reduction to $\mathcal{A} \sim \mathcal{O}(0.1)$, comparable to the estimate of~\cite{Schmitt:2024pby}. 

    \item Within the simulated range, the spectrum scales as $\Omega_\rmii{GW} \propto f^\frac{1}{2}$ in the IR and drops exponentially in the UV, which may allow a tachyonic transition to be distinguished from strongly supercooled FOPTs~\cite{Lewicki:2025hxg}. Establishing this requires larger simulations probing
    smaller wavenumbers, together with a dedicated parameter-reconstruction analysis.
    \item Our mechanism brings a substantial part of the model parameter space within reach of future GW observatories (see fig.~\ref{fig:SNRs}). Remarkably, LISA and ET probe complementary regions of parameter space, offering the prospect of testing and potentially falsifying the model in the medium term.
\end{itemize}
Our results are not restricted to the $\UBL$ SM extension. 
Since the simulations use a generic symmetry-breaking potential matched through $\mQCD/H$, the fit templates can be applied to other CSI models by computing this ratio, without running further simulations, provided the IR matching holds.

Several aspects warrant further study.
Most importantly, simulations with the full logarithmic potential, or with surrogate potentials at larger mass ratio $r$ and higher resolution, would quantify the systematic uncertainty on $\mathcal{A}$ identified in Sec.~\ref{sec:limitations}. 
Beyond the scalar sector, including the $Z'$ gauge field, the Higgs, and interactions with the residual plasma would allow for a self-consistent treatment of particle production, reheating, and the equation of state after the transition. 
Finally, tachyonic instabilities are not restricted to the regime studied here. 
In strongly supercooled FOPTs, the scalar field inside the nucleated bubbles experiences a tachyonic resonance, and linearized analyses indicate that a substantial fraction of the released vacuum energy is transferred to
fluctuations~\cite{Kulejewski:2026rlb}. 
Lattice setups similar to ours could follow the non-linear stage of this process and its imprint on the GW spectrum.

\begin{acknowledgments}
We thank T.~Caldas, L.~Sagunski, and J.~van de Vis for fruitful discussions.
We also thank A.~Papageorgiou and N.~Ramberg for comments on the manuscript.
DS is funded by the DFG through the Emmy Noether Programme Project No. 548044346. 
We acknowledge support by
the Deutsche Forschungsgemeinschaft (DFG, German Research Foundation) through
the CRC-TR 211 `Strong-interaction matter under extreme conditions' --
project no.\ 315477589 -- TRR 211.
\end{acknowledgments}

\appendix

\section{Dependence on $\mu$}\label{app:mu}
\begin{figure}[t]
    \centering
    \includegraphics[width=\linewidth]{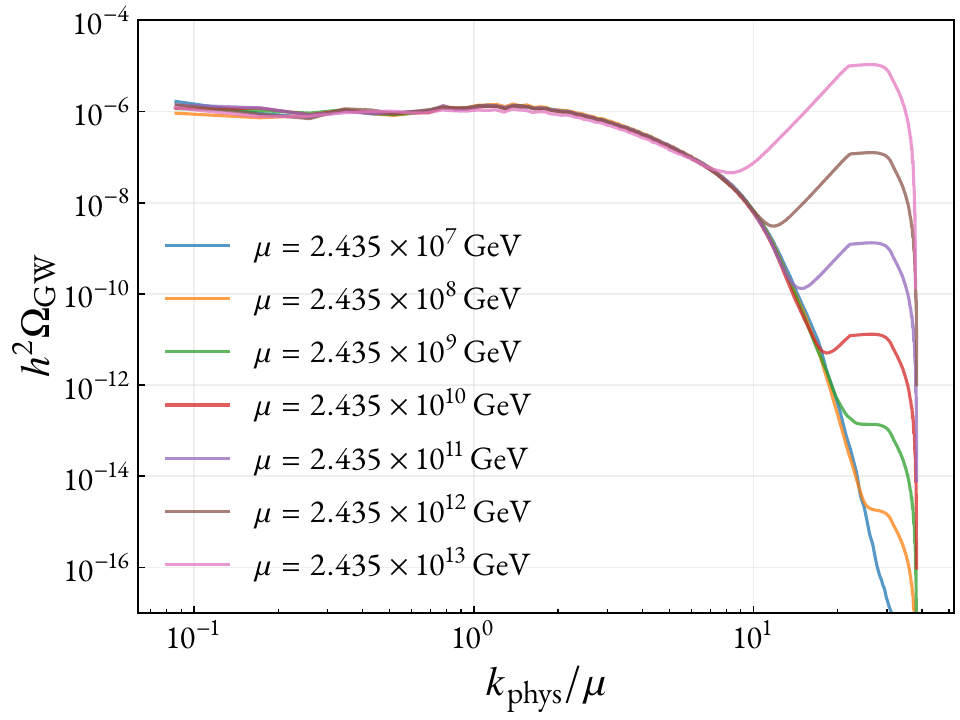}
    \caption{Dependence of the GW spectrum~(at the time of production) on the employed value of $\mu$, while keeping $\muHsim = 10^3$ fixed. Clearly, the IR part of the GW spectrum, generated via the tachyonic resonance, only depends on the ratio $\muHsim$, as expected from the analytic relation~\eqref{eq:SGWB_amplitude_estimate}. The peak in the UV for large $\mu$ comes from the initial conditions, hence is unphysical and therefore omitted in our analysis. 
    }
    \label{fig:GW_mu_dependence}
\end{figure}

For our simulations, we use the surrogate Mexican-hat potential introduced in eq.~\eqref{eq:V_sim}.
We then vary the ratio $\muHsim$ and extract the resulting GW spectra. 
In terms of the simulation parameters $\{\mu,\lambda\}$, this ratio is given by eq.~\eqref{eq:mu_over_H_mexican_hat}.
Hence, different combinations of $\mu$ and $\lambda$ give the same ratio $\muHsim$.
In this appendix, we discuss the dependence of our results on the exact choice of simulation parameters.
To this end, we again fix $\muHsim = 10^3$.
We vary $2.435 \times 10^7\,\mathrm{GeV}\leq\mu\leq 2.435 \times 10^{13}\,\mathrm{GeV}$ and adjust $\lambda$ accordingly to keep $\muHsim$ fixed.
The resulting GW spectra at the time of production are shown in fig.~\ref{fig:GW_mu_dependence}.
First, we note that the IR part of the spectrum does not depend on the absolute scale of $\mu$, but only on the ratio $(\mu/H)_\mathrm{sim}$, as expected from our analytic estimate~\eqref{eq:SGWB_amplitude_estimate}.
This is exactly the regime $k_\mathrm{phys} < \mu$ where the tachyonic resonance efficiently amplifies unstable modes.
However, for larger $\mu$, a secondary peak appears in the UV (see also fig.~\ref{fig:power_spec}).
The reason for this is twofold.

\begin{figure}
    \centering
    \includegraphics[width=\linewidth]{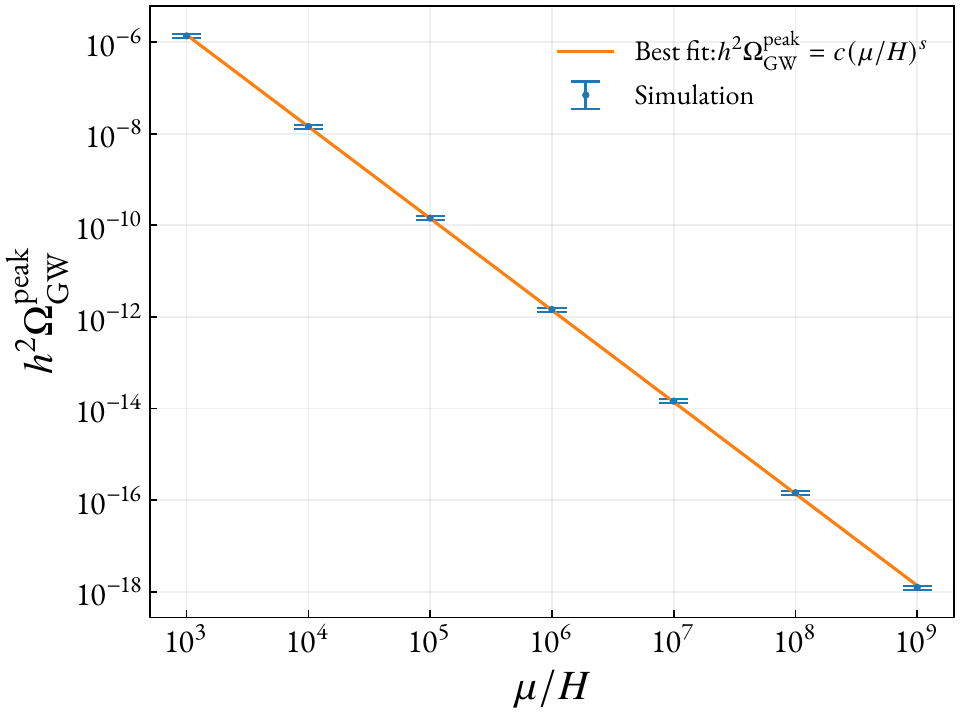}
    \caption{Fit of the peak amplitude as a function of $\muHsim$. The numerics reproduce the analytic $\Omega_\rmii{GW} \propto (H/\mu)_\rmi{sim}^2$ estimate~\eqref{eq:SGWB_amplitude_estimate}.}
    \label{fig:GW_fit_all}
\end{figure}

First, the initial energy density of modes in the tachyonic band scales as 
\begin{equation}
    \rho_{\delta\varphi} = \frac{1}{4\pi^2}\int_0^{k_\mathrm{max}} \mathrm{d}k\,k^2 \left(k^2 u_k^2 + u_k'^2\right) \approx \mu^4 \, ,
\end{equation}
where $u_k$ are the scalar mode functions. 
For this estimate, we have neglected cosmic expansion and set $k_\mathrm{max} \approx \mu$. 

The absolute value of $\mu$ has no physical meaning in the surrogate model: the dynamics depend only on $(\mu/H)_{\rm sim}$, and $\mu$ merely sets the would-be energy scale of the transition. 
It does, however, fix the size of the initial vacuum fluctuations relative to the false vacuum energy. With $\rho_{\delta\varphi}\sim\mu^4$ and
$\rho_{\rm tot}=V_0=\mu^4/(4\lambda)$, eq.~\eqref{eq:mu_over_H_mexican_hat} gives
\begin{equation}\label{eq:rho_dphi_ratio}
  \frac{\rho_{\delta\varphi}}{\rho_{\rm tot}} \sim \lambda
  \sim \left(\frac{\mu}{H}\right)_{\rm sim}^2 \frac{\mu^2}{\MPl^2}\,.
\end{equation}
In the physical model the same relation holds with $\mu\to m_{\varphi,\rm QCD}$.
At fixed $(\mu/H)_{\rm sim}$, our simulations therefore overestimate the relative
energy in the initial UV fluctuations by a factor $(\mu/m_{\varphi,\rm QCD})^2$.
These modes lie outside the tachyonic band, are never amplified, and simply retain their initial occupation, which also places them outside the regime of validity of the classical-statistical approximation. 
Consistently, fig.~\ref{fig:GW_mu_dependence} shows that the UV feature decreases monotonically with $\mu$ and has disappeared for $\mu \lesssim 10^{8}\,\mathrm{GeV}$, while the IR part of the spectrum is unchanged over six orders of magnitude in $\mu$. For physical values $\mu\sim m_{\varphi,\rm QCD}$ it would be absent entirely.

Second, the GW source is quadratic in the scalar field, such that in Fourier space it involves the convolution $\int\!\mathrm{d}^3p\,\delta\varphi(\boldsymbol{p})\,\delta\varphi(\boldsymbol{k}-\boldsymbol{p})$.
Two scalar modes close to the lattice cutoff hence source anisotropic stress at wavenumbers up to $2\tilde{k}_\rmii{UV}$, where
\begin{equation}\label{eq:Nyquist}
    \tilde{k}_\rmii{UV} = \frac{N}{2}\,\tilde{k}_\rmii{IR}
\end{equation}
is the Nyquist momentum, i.e.\ the largest wavenumber resolved in each spatial direction. 
Here, $N$ is the number of lattice points per direction and $\tilde{k}_\rmii{IR} = k_\rmii{IR}/\mu$ is the IR cutoff. Power above $\tilde{k}_\rmii{UV}$ cannot be represented on the lattice and hence accumulates just below the cutoff. 
The size of this spurious contribution is set by the occupation of the modes near the cutoff, which are never amplified and whose relative energy density grows as
$(\mu/m_{\varphi,\rm QCD})^2$, cf.\ eq.~\eqref{eq:rho_dphi_ratio}. This explains
both the location of the secondary peak, at the Nyquist scale, and its growth
with $\mu$. 
We therefore identify the UV peak as
an artifact of the initial conditions and the finite UV cutoff, and restrict our
GW analysis to $k_{\rm phys} < 4\mu$, where the signal is robust under a
variation of $\mu$.

\section{Gravitational-wave fit} \label{app:GW}
In this section, we discuss our fitting procedure in more detail.
First, we fit the peak dependence on $\muHsim$.
To this end, we perform simulations in the range $10^3 \leq \muHsim \leq 10^9$ and extract the peak amplitude.
We find that the largest uncertainty comes from the stochastic realization of the initial vacuum fluctuations, which yields a scatter of $\mathcal{O}(5-10)\%$.
Therefore we assign a conservative $10\%$ error to each of the peak amplitudes, which is shown by the blue points in fig.~\ref{fig:GW_fit_all}.
These uncertainties are then used in the fit~(orange) that determines 
\begin{equation}
    \mathcal{A} = 1.479 \pm 0.105\,, \qquad s = 2.004\pm 0.005 \, ,
\end{equation}
which is consistent with a quadratic dependence $\Omega_\rmii{GW} \propto \muHsim^2$, confirming the analytic expectation~\eqref{eq:SGWB_amplitude_estimate}.
Furthermore, $\mathcal{A} \sim \mathcal{O}(1)$ exceeds previous estimates~\cite{Schmitt:2024pby}.

Next, we determine the position of the GW peak. 
To this end, we compute the average peak wavenumber $\langle(k_\rmi{phys}/\mu)_\rmi{peak}\rangle$ over the time interval $\tilde{\eta}_\rmi{sat} \approx 120$, where we observe the GW signal to saturate, until the end of the simulation $\tilde{\eta}_\rmi{end} = 150$.
We then assign an uncertainty
\begin{equation}
    \sigma_\rmi{peak} = \sqrt{\sigma_\rmi{time}^2 + \sigma_\rmi{bin}^2}
\end{equation}
to all simulated values of $\muHsim$, where $\sigma_\rmi{time}$ is the standard deviation of $(k_\rmi{phys}/\mu)_\rmi{peak}$ over the averaging interval. The constant
binning uncertainty corresponds to half of the momentum spacing $\Delta (k_\mathrm{phys}/\mu) \simeq 0.1$ used in the simulations.
This reveals that the peak position is independent of the employed $\muHsim$.
In particular, we find
\begin{equation}\label{eq:characteristic_peak}
    \left\langle\left(\frac{k_\rmi{phys}}{\mu}\right)_\rmi{peak}\right\rangle_{\tilde{\eta}\in[\tilde{\eta}_\rmi{sat},\tilde{\eta}_\rmi{end}]} = 1.30\pm 0.05\, .
\end{equation}
Again, this matches the analytic expectation that the peak scale is set by the initial tachyonic mass scale $\mu$ up to an $\mathcal{O}(1)$ factor, which is determined by the non-linear dynamics.

\begin{figure}
    \centering
    \includegraphics[width=\linewidth]{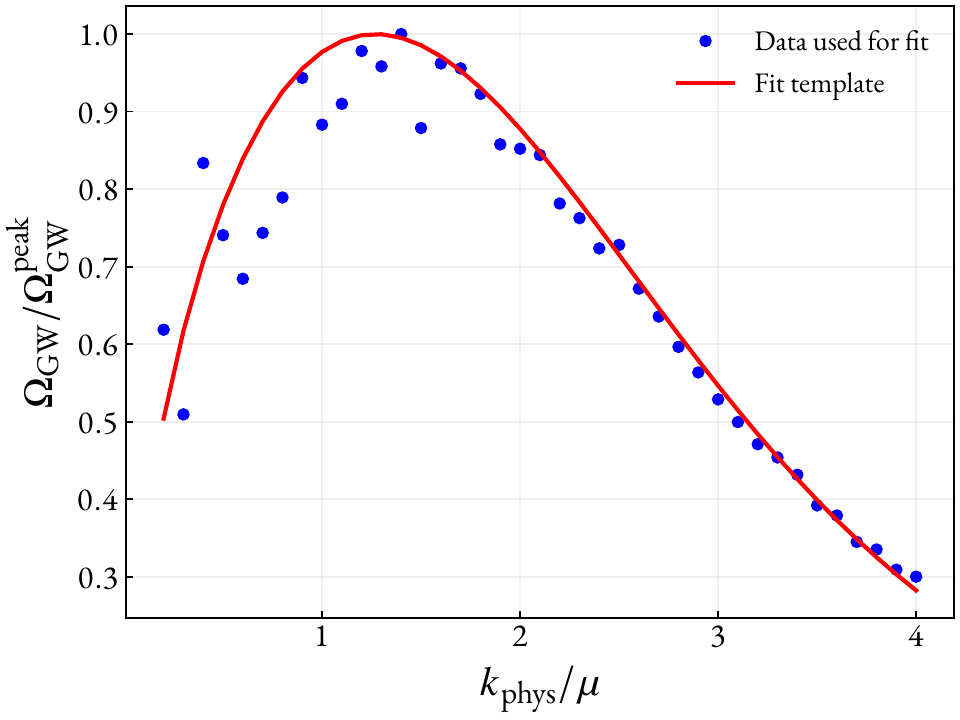}
    \caption{Representative spectral fit for $\muHsim = 10^8$. The blue dots denote the simulation results, while the red curve is the best fit obtained via the template~\eqref{eq:GW_fit}.}
    \label{fig:GW_fit}
\end{figure}

We then proceed by fitting the spectral shape of the GW signal, using the template~\eqref{eq:GW_fit}.
A representative example is shown in fig.~\ref{fig:GW_fit}, where we use $\muHsim = 10^8$. 
Here, the blue points denote the simulation results, while the red curve is the best-fit curve, with fit parameters
\begin{equation}
\begin{split}
     \kappa_\rmi{peak} &= 1.27\pm 0.05 \,, \\
     \gamma &= 1.4\pm 0.3 \, ,\\
     p &= 0.57 \pm 0.07 \, .
\end{split}
\end{equation}
Note that we restrict ourselves to $k_\rmi{phys} < 4 \mu$, i.e., we omit the unphysical peak in the UV, as discussed in the previous section.
The template captures both the broad maximum and the subsequent decrease of the numerical spectrum, despite some remaining bin-to-bin fluctuations.
We repeat the fit procedure for all other simulations.
We then compute the average fit parameters of the entire simulation ensemble, which yields
\begin{equation}\label{eq:average_fit_vals}
\begin{split}
     \bar{\kappa}_\rmi{peak} &= 1.21\pm 0.09 \,, \\
     \bar{\gamma} &= 1.43\pm 0.18 \, ,\\
     \bar{p} &= 0.52 \pm 0.05 \, .
\end{split}
\end{equation}
Note that the peak position agrees closely with the characteristic value~\eqref{eq:characteristic_peak} determined independently.
The averaged values~\eqref{eq:average_fit_vals} are listed in table~\ref{tab:fit_parameters}, shown in fig.~\ref{fig:GW_spec_all_mu}, and finally used for the GW predictions in sec.~\ref{sec:obs_prospects}.

\section{Convergence tests}\label{app:convergence}
To test the convergence of our main simulations, we perform runs with varying lattice spacing
\begin{equation}
    \delta\tilde{x} = \frac{\tilde{L}}{N} \, ,
\end{equation}
where $N$ is the number of lattice points per spatial direction and 
\begin{equation}
    \tilde{L} = \frac{2\pi}{\tilde{k}_\rmii{IR}} \, .
\end{equation}
Here, $\tilde{k}_\rmii{IR} = k_\rmii{IR}/\mu$ is the dimensionless IR cutoff which we fix to $\tilde{k}_\rmii{IR} = 0.1$ to obtain sufficient UV coverage.
The Nyquist momentum in each spatial direction is given by eq.~\eqref{eq:Nyquist}.

\begin{figure*}
    \centering
    \includegraphics[width=\linewidth]{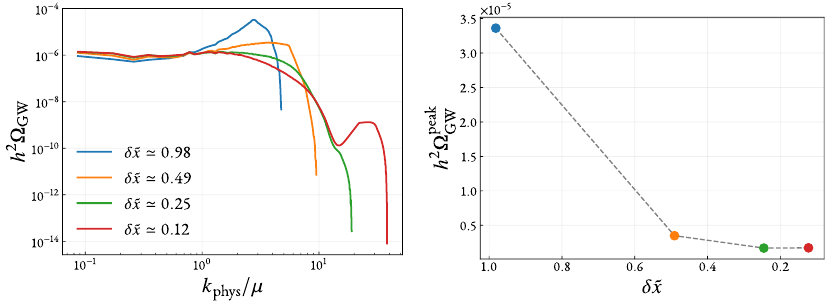}
    \includegraphics[width=\linewidth]{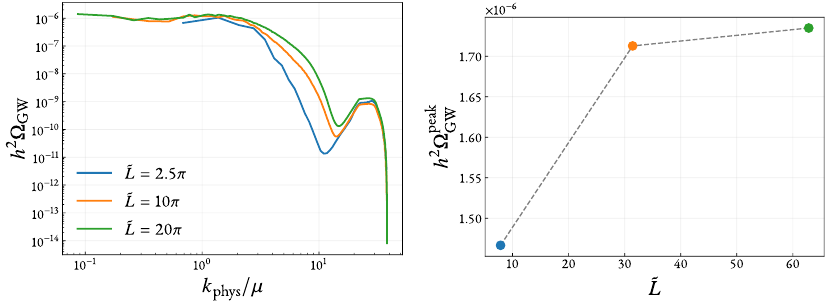}
    \caption{Upper panel: Spatial-resolution comparison for $\muHsim = 10^3$. Left: gravitational-wave spectra at the end of the simulation for different $N\in\{64,128,256,512\}$. Right: corresponding peak amplitudes as a function of $\delta\tilde{x}$, with the colors matching those of the spectra in the left panel. The GW amplitude quickly converges with increasing resolution. The point at $\delta\tilde{x} = 0.12$, corresponding to $N = 512$, is the resolution used for the main simulations. 
    Lower panel: Box size comparison at fixed spatial resolution $\delta \tilde{x}$. Left: GW spectra at $\tilde{\eta} = 150$ for different box sizes, using $(N,\tilde{k}_\rmii{IR}) \in \{(64,0.8), (256,0.2), (512,0.1)\}$~(blue, orange, green). Right: GW peak as a function of $\tilde{L}$, where the colors match the left panel. The configuration $(N,\tilde{k}_\rmii{IR}) = (512,0.1)$ is used for our main simulations.}
    \label{fig:spatial_res}
\end{figure*}

The upper panel of fig.~\ref{fig:spatial_res} shows the GW spectrum~(left) and its peak value~(right) as a function of wavenumber and spatial resolution $\delta\tilde{x}$, respectively.
Here, we set $\muHsim = 10^3$.
The four colored curves hence correspond to different lattice spacings with $N \in \{64,128,256,512\}$.
While the IR behavior agrees across the entire ensemble, we observe the emergence of a UV peak at coarse resolution.
This peak vanishes when increasing $N$, indicating good UV resolution.
Note, however, that a small UV peak remains, which is an artifact of the initial conditions and therefore unphysical~(see discussion in appendix~\ref{app:mu}).

Accordingly, the right panel shows a spurious $\mathcal{O}(10)$ enhancement of the GW peak amplitude at $N=64$. As the number of lattice points is increased, the GW amplitude rapidly converges. We therefore conclude that $N=512$ is sufficient for our main simulations.

Furthermore, we study the impact of finite-volume effects.
To this end, we repeat the simulations at $\muHsim = 10^3$ with fixed spatial resolution and varying box size $\tilde{L}$.
The results are shown in the lower panel of fig.~\ref{fig:spatial_res}.
In particular, we employ $(N,\tilde{k}_\rmii{IR}) \in \{(64,0.8), (256,0.2), (512,0.1)\}$~(blue, orange, green), which leaves $\delta \tilde{x}$ and $\tilde{k}_\rmii{UV}$ constant.
The resulting box sizes are $\tilde{L} \in \{2.5\pi,10\pi,20\pi\}$ in program units.
For small box sizes, we observe an overall reduction of the GW signal~(left).
Increasing the box size increases the amplitude and extends the signal to the IR.
The extracted IR peak amplitude~(right) shows an $\mathcal{O}(10)\%$ shift from $\tilde{L} = 2.5 \pi \to 10\pi$, while the larger boxes agree at the percent level, clearly indicating convergence.
Note that some volume dependence remains in the ultraviolet tail. 
Since the spatial resolution is identical in all three runs, this cannot be attributed to a changing ultraviolet cut-off. 
Instead, a larger box contains more long-wavelength modes and provides denser sampling of momentum space, which can feed into the later non-linear evolution.
The IR peak, which we are mainly interested in, is considerably more robust.
Hence, we employ $(N,\tilde{k}_\rmii{IR}) = (512,0.1)$ in our main simulations.

\bibliographystyle{apsrev4-1}
\bibliography{biblio.bib}

@article{Figueroa:2020rrl,
    author = "Figueroa, Daniel G. and Florio, Adrien and Torrenti, Francisco and Valkenburg, Wessel",
    title = "{The art of simulating the early Universe -- Part I}",
    eprint = "2006.15122",
    archivePrefix = "arXiv",
    primaryClass = "astro-ph.CO",
    doi = "10.1088/1475-7516/2021/04/035",
    journal = "JCAP",
    volume = "04",
    pages = "035",
    year = "2021"
}

@article{Sagunski:2023ynd,
    author = "Sagunski, Laura and Schicho, Philipp and Schmitt, Daniel",
    title = "{Supercool exit: Gravitational waves from QCD-triggered conformal symmetry breaking}",
    eprint = "2303.02450",
    archivePrefix = "arXiv",
    primaryClass = "hep-ph",
    doi = "10.1103/PhysRevD.107.123512",
    journal = "Phys. Rev. D",
    volume = "107",
    number = "12",
    pages = "123512",
    year = "2023"
}

@article{Madge:2021abk,
    author = "Madge, Eric and Ratzinger, Wolfram and Schmitt, Daniel and Schwaller, Pedro",
    title = "{Audible axions with a booster: Stochastic gravitational waves from rotating ALPs}",
    eprint = "2111.12730",
    archivePrefix = "arXiv",
    primaryClass = "hep-ph",
    reportNumber = "MITP-21-063",
    doi = "10.21468/SciPostPhys.12.5.171",
    journal = "SciPost Phys.",
    volume = "12",
    number = "5",
    pages = "171",
    year = "2022"
}

@article{Figueroa:2017vfa,
    author = "Figueroa, Daniel G. and Torrenti, Francisco",
    title = "{Gravitational wave production from preheating: parameter dependence}",
    eprint = "1707.04533",
    archivePrefix = "arXiv",
    primaryClass = "astro-ph.CO",
    reportNumber = "CERN-TH-2017-152, IFT-UAM-CSIC-17-069",
    doi = "10.1088/1475-7516/2017/10/057",
    journal = "JCAP",
    volume = "10",
    pages = "057",
    year = "2017"
}

@article{Caprini:2018mtu,
    author = "Caprini, Chiara and Figueroa, Daniel G.",
    title = "{Cosmological Backgrounds of Gravitational Waves}",
    eprint = "1801.04268",
    archivePrefix = "arXiv",
    primaryClass = "astro-ph.CO",
    doi = "10.1088/1361-6382/aac608",
    journal = "Class. Quant. Grav.",
    volume = "35",
    number = "16",
    pages = "163001",
    year = "2018"
}

@article{Coleman:1973jx,
    author = "Coleman, Sidney R. and Weinberg, Erick J.",
    title = "{Radiative Corrections as the Origin of Spontaneous Symmetry Breaking}",
    doi = "10.1103/PhysRevD.7.1888",
    journal = "Phys. Rev. D",
    volume = "7",
    pages = "1888--1910",
    year = "1973"
}

@article{Jinno:2016knw,
    author = "Jinno, Ryusuke and Takimoto, Masahiro",
    title = "{Probing a classically conformal B-L model with gravitational waves}",
    eprint = "1604.05035",
    archivePrefix = "arXiv",
    primaryClass = "hep-ph",
    reportNumber = "KEK-TH-1896",
    doi = "10.1103/PhysRevD.95.015020",
    journal = "Phys. Rev. D",
    volume = "95",
    number = "1",
    pages = "015020",
    year = "2017"
}

@article{Ametani:2015jla,
    author = "Ametani, Yoshitaka and Aoki, Mayumi and Goto, Hiromitsu and Kubo, Jisuke",
    title = "{Nambu-Goldstone Dark Matter in a Scale Invariant Bright Hidden Sector}",
    eprint = "1505.00128",
    archivePrefix = "arXiv",
    primaryClass = "hep-ph",
    reportNumber = "KANAZAWA-15-04",
    doi = "10.1103/PhysRevD.91.115007",
    journal = "Phys. Rev. D",
    volume = "91",
    number = "11",
    pages = "115007",
    year = "2015"
}

@article{Holthausen:2013ota,
    author = "Holthausen, Martin and Kubo, Jisuke and Lim, Kher Sham and Lindner, Manfred",
    title = "{Electroweak and Conformal Symmetry Breaking by a Strongly Coupled Hidden Sector}",
    eprint = "1310.4423",
    archivePrefix = "arXiv",
    primaryClass = "hep-ph",
    reportNumber = "KANAZAWA-10-13",
    doi = "10.1007/JHEP12(2013)076",
    journal = "JHEP",
    volume = "12",
    pages = "076",
    year = "2013"
}

@article{Kierkla:2022odc,
    author = "Kierkla, Maciej and Karam, Alexandros and Swiezewska, Bogumila",
    title = "{Conformal model for gravitational waves and dark matter: A status update}",
    eprint = "2210.07075",
    archivePrefix = "arXiv",
    primaryClass = "astro-ph.CO",
    doi = "10.1007/JHEP03(2023)007",
    journal = "JHEP",
    volume = "03",
    pages = "007",
    month = "10",
    year = "2023"
}

@article{Baratella:2018pxi,
    author = "Baratella, Pietro and Pomarol, Alex and Rompineve, Fabrizio",
    title = "{The Supercooled Universe}",
    eprint = "1812.06996",
    archivePrefix = "arXiv",
    primaryClass = "hep-ph",
    doi = "10.1007/JHEP03(2019)100",
    journal = "JHEP",
    volume = "03",
    pages = "100",
    year = "2019"
}

@article{Marzo:2018nov,
    author = "Marzo, Carlo and Marzola, Luca and Vaskonen, Ville",
    title = "{Phase transition and vacuum stability in the classically conformal B\textendash{}L model}",
    eprint = "1811.11169",
    archivePrefix = "arXiv",
    primaryClass = "hep-ph",
    reportNumber = "KCL-PH-TH/2018-68",
    doi = "10.1140/epjc/s10052-019-7076-x",
    journal = "Eur. Phys. J. C",
    volume = "79",
    number = "7",
    pages = "601",
    year = "2019"
}

@article{Prokopec:2018tnq,
    author = "Prokopec, Tomislav and Rezacek, Jonas and \'Swie\.zewska, Bogumi\l{}a",
    title = "{Gravitational waves from conformal symmetry breaking}",
    eprint = "1809.11129",
    archivePrefix = "arXiv",
    primaryClass = "hep-ph",
    doi = "10.1088/1475-7516/2019/02/009",
    journal = "JCAP",
    volume = "02",
    pages = "009",
    year = "2019"
}

@article{Ellis:2020nnr,
    author = "Ellis, John and Lewicki, Marek and Vaskonen, Ville",
    title = "{Updated predictions for gravitational waves produced in a strongly supercooled phase transition}",
    eprint = "2007.15586",
    archivePrefix = "arXiv",
    primaryClass = "astro-ph.CO",
    reportNumber = "KCL-PH-TH/2020-40, CERN-TH-2020-129",
    doi = "10.1088/1475-7516/2020/11/020",
    journal = "JCAP",
    volume = "11",
    pages = "020",
    year = "2020"
}

@article{Khoze:2014xha,
    author = "Khoze, Valentin V. and McCabe, Christopher and Ro, Gunnar",
    title = "{Higgs vacuum stability from the dark matter portal}",
    eprint = "1403.4953",
    archivePrefix = "arXiv",
    primaryClass = "hep-ph",
    reportNumber = "IPPP-14-22, DCPT-14-44",
    doi = "10.1007/JHEP08(2014)026",
    journal = "JHEP",
    volume = "08",
    pages = "026",
    year = "2014"
}

@article{Iso:2017uuu,
    author = "Iso, Satoshi and Serpico, Pasquale D. and Shimada, Kengo",
    title = "{QCD-Electroweak First-Order Phase Transition in a Supercooled Universe}",
    eprint = "1704.04955",
    archivePrefix = "arXiv",
    primaryClass = "hep-ph",
    reportNumber = "KEK-TH-1969, LAPTH-008-17",
    doi = "10.1103/PhysRevLett.119.141301",
    journal = "Phys. Rev. Lett.",
    volume = "119",
    number = "14",
    pages = "141301",
    year = "2017"
}

@article{Iso:2009ss,
    author = "Iso, Satoshi and Okada, Nobuchika and Orikasa, Yuta",
    title = "{Classically conformal $B-L$ extended Standard Model}",
    eprint = "0902.4050",
    archivePrefix = "arXiv",
    primaryClass = "hep-ph",
    reportNumber = "KEK-TH-1303",
    doi = "10.1016/j.physletb.2009.04.046",
    journal = "Phys. Lett. B",
    volume = "676",
    pages = "81--87",
    year = "2009"
}

@article{Englert:2013gz,
    author = "Englert, Christoph and Jaeckel, Joerg and Khoze, V. V. and Spannowsky, Michael",
    title = "{Emergence of the Electroweak Scale through the Higgs Portal}",
    eprint = "1301.4224",
    archivePrefix = "arXiv",
    primaryClass = "hep-ph",
    reportNumber = "DCPT-13-04, IPPP-13-02",
    doi = "10.1007/JHEP04(2013)060",
    journal = "JHEP",
    volume = "04",
    pages = "060",
    year = "2013"
}

@article{vonHarling:2017yew,
    author = "von Harling, Benedict and Servant, Geraldine",
    title = "{QCD-induced Electroweak Phase Transition}",
    eprint = "1711.11554",
    archivePrefix = "arXiv",
    primaryClass = "hep-ph",
    reportNumber = "DESY-17-056",
    doi = "10.1007/JHEP01(2018)159",
    journal = "JHEP",
    volume = "01",
    pages = "159",
    year = "2018"
}

@article{Ellis:2018mja,
    author = "Ellis, John and Lewicki, Marek and No, Jos\'e Miguel",
    title = "{On the Maximal Strength of a First-Order Electroweak Phase Transition and its Gravitational Wave Signal}",
    eprint = "1809.08242",
    archivePrefix = "arXiv",
    primaryClass = "hep-ph",
    reportNumber = "KCL-PH-TH/2018-46, CERN-TH/2018-197, IFT-UAM/CSIC-18-94, CERN-TH-2018-197",
    doi = "10.1088/1475-7516/2019/04/003",
    journal = "JCAP",
    volume = "04",
    pages = "003",
    year = "2019"
}

@article{Crowder:2005nr,
    author = "Crowder, Jeff and Cornish, Neil J.",
    title = "{Beyond LISA: Exploring future gravitational wave missions}",
    eprint = "gr-qc/0506015",
    archivePrefix = "arXiv",
    doi = "10.1103/PhysRevD.72.083005",
    journal = "Phys. Rev. D",
    volume = "72",
    pages = "083005",
    year = "2005"
}

@ARTICLE{2017arXiv170200786A,
       author = {{LISA collaboration}},
        title = "{Laser Interferometer Space Antenna}",
      journal = {arXiv e-prints},
         year = 2017,
        month = feb,
          eid = {arXiv:1702.00786},
        pages = {arXiv:1702.00786},
archivePrefix = {arXiv},
       eprint = {1702.00786},
 primaryClass = {astro-ph.IM},
       adsurl = {https://ui.adsabs.harvard.edu/abs/2017arXiv170200786A}
}

@article{Espinosa:2008kw,
    author = "Espinosa, J. R. and Konstandin, T. and No, J. M. and Quiros, M.",
    title = "{Some Cosmological Implications of Hidden Sectors}",
    eprint = "0809.3215",
    archivePrefix = "arXiv",
    primaryClass = "hep-ph",
    reportNumber = "CERN-PH-TH-2008-196, IFT-UAM-CSIC-08-54, UAB-FT-655",
    doi = "10.1103/PhysRevD.78.123528",
    journal = "Phys. Rev. D",
    volume = "78",
    pages = "123528",
    year = "2008"
}

@article{Iso:2009nw,
    author = "Iso, Satoshi and Okada, Nobuchika and Orikasa, Yuta",
    title = "{The minimal B-L model naturally realized at TeV scale}",
    eprint = "0909.0128",
    archivePrefix = "arXiv",
    primaryClass = "hep-ph",
    reportNumber = "KEK-TH-1327",
    doi = "10.1103/PhysRevD.80.115007",
    journal = "Phys. Rev. D",
    volume = "80",
    pages = "115007",
    year = "2009"
}

@article{Heikinheimo:2013fta,
    author = "Heikinheimo, Matti and Racioppi, Antonio and Raidal, Martti and Spethmann, Christian and Tuominen, Kimmo",
    title = "{Physical Naturalness and Dynamical Breaking of Classical Scale Invariance}",
    eprint = "1304.7006",
    archivePrefix = "arXiv",
    primaryClass = "hep-ph",
    doi = "10.1142/S0217732314500771",
    journal = "Mod. Phys. Lett. A",
    volume = "29",
    pages = "1450077",
    year = "2014"
}

@article{Farzinnia:2013pga,
    author = "Farzinnia, Arsham and He, Hong-Jian and Ren, Jing",
    title = "{Natural Electroweak Symmetry Breaking from Scale Invariant Higgs Mechanism}",
    eprint = "1308.0295",
    archivePrefix = "arXiv",
    primaryClass = "hep-ph",
    doi = "10.1016/j.physletb.2013.09.060",
    journal = "Phys. Lett. B",
    volume = "727",
    pages = "141--150",
    year = "2013"
}

@article{Hur:2011sv,
    author = "Hur, Taeil and Ko, P.",
    title = "{Scale invariant extension of the standard model with strongly interacting hidden sector}",
    eprint = "1103.2571",
    archivePrefix = "arXiv",
    primaryClass = "hep-ph",
    reportNumber = "KIAS-PREPRINT:-P11010",
    doi = "10.1103/PhysRevLett.106.141802",
    journal = "Phys. Rev. Lett.",
    volume = "106",
    pages = "141802",
    year = "2011"
}

@article{Meissner:2006zh,
    author = "Meissner, Krzysztof A. and Nicolai, Hermann",
    title = "{Conformal Symmetry and the Standard Model}",
    eprint = "hep-th/0612165",
    archivePrefix = "arXiv",
    doi = "10.1016/j.physletb.2007.03.023",
    journal = "Phys. Lett. B",
    volume = "648",
    pages = "312--317",
    year = "2007"
}

@article{Foot:2007iy,
    author = "Foot, Robert and Kobakhidze, Archil and McDonald, Kristian L. and Volkas, Raymond R.",
    title = "{A Solution to the hierarchy problem from an almost decoupled hidden sector within a classically scale invariant theory}",
    eprint = "0709.2750",
    archivePrefix = "arXiv",
    primaryClass = "hep-ph",
    doi = "10.1103/PhysRevD.77.035006",
    journal = "Phys. Rev. D",
    volume = "77",
    pages = "035006",
    year = "2008"
}

@article{Iso:2012jn,
    author = "Iso, Satoshi and Orikasa, Yuta",
    title = "{TeV Scale B-L model with a flat Higgs potential at the Planck scale: In view of the hierarchy problem}",
    eprint = "1210.2848",
    archivePrefix = "arXiv",
    primaryClass = "hep-ph",
    reportNumber = "KEK-TH-1327, OU-HET-762-2012, KEK-TH-1837",
    doi = "10.1093/ptep/pts099",
    journal = "PTEP",
    volume = "2013",
    pages = "023B08",
    year = "2013"
}

@article{Hashimoto:2013hta,
    author = "Hashimoto, Michio and Iso, Satoshi and Orikasa, Yuta",
    title = "{Radiative symmetry breaking at the Fermi scale and flat potential at the Planck scale}",
    eprint = "1310.4304",
    archivePrefix = "arXiv",
    primaryClass = "hep-ph",
    reportNumber = "KEK-TH1678, OU-HET795, KEK-TH-1678",
    doi = "10.1103/PhysRevD.89.016019",
    journal = "Phys. Rev. D",
    volume = "89",
    number = "1",
    pages = "016019",
    year = "2014"
}

@article{Kubo:2014ova,
    author = "Kubo, Jisuke and Lim, Kher Sham and Lindner, Manfred",
    title = "{Electroweak Symmetry Breaking via QCD}",
    eprint = "1403.4262",
    archivePrefix = "arXiv",
    primaryClass = "hep-ph",
    doi = "10.1103/PhysRevLett.113.091604",
    journal = "Phys. Rev. Lett.",
    volume = "113",
    pages = "091604",
    year = "2014"
}

@article{Hatanaka:2016rek,
    author = "Hatanaka, Hisaki and Jung, Dong-Won and Ko, Pyungwon",
    title = "{AdS/QCD approach to the scale-invariant extension of the standard model with a strongly interacting hidden sector}",
    eprint = "1606.02969",
    archivePrefix = "arXiv",
    primaryClass = "hep-ph",
    doi = "10.1007/JHEP08(2016)094",
    journal = "JHEP",
    volume = "08",
    pages = "094",
    year = "2016"
}

@article{Kubo:2015joa,
    author = "Kubo, Jisuke and Yamada, Masatoshi",
    title = "{Scale and electroweak first-order phase transitions}",
    eprint = "1506.06460",
    archivePrefix = "arXiv",
    primaryClass = "hep-ph",
    reportNumber = "KANAZAWA-15-09",
    doi = "10.1093/ptep/ptv114",
    journal = "PTEP",
    volume = "2015",
    number = "9",
    pages = "093B01",
    year = "2015"
}

@misc{LISACosmologyWorkingGroup:2022jok,
    author = "Auclair, Pierre and others",
    collaboration = "LISA Cosmology Working Group",
    title = "{Cosmology with the Laser Interferometer Space Antenna}",
    eprint = "2204.05434",
    archivePrefix = "arXiv",
    primaryClass = "astro-ph.CO",
    reportNumber = "LISA CosWG-22-03, FERMILAB-PUB-22-349-SCD",
    month = "4",
    year = "2022"
}

@article{Punturo:2010zz,
    author = "Punturo, M. and others",
    editor = "Ricci, Fulvio",
    title = "{The Einstein Telescope: A third-generation gravitational wave observatory}",
    doi = "10.1088/0264-9381/27/19/194002",
    journal = "Class. Quant. Grav.",
    volume = "27",
    pages = "194002",
    year = "2010"
}

@article{Kajantie:1995dw,
    author = "Kajantie, K. and Laine, M. and Rummukainen, K. and Shaposhnikov, Mikhail E.",
    title = "{Generic rules for high temperature dimensional reduction and their application to the standard model}",
    eprint = "hep-ph/9508379",
    archivePrefix = "arXiv",
    reportNumber = "CERN-TH-95-226, HU-TFT-95-50, IUHET-312",
    doi = "10.1016/0550-3213(95)00549-8",
    journal = "Nucl. Phys. B",
    volume = "458",
    pages = "90--136",
    year = "1996"
}

@article{Kierkla:2023von,
    author = "Kierkla, Maciej and Swiezewska, Bogumila and Tenkanen, Tuomas V. I. and van de Vis, Jorinde",
    title = "{Gravitational waves from supercooled phase transitions: dimensional transmutation meets dimensional reduction}",
    eprint = "2312.12413",
    archivePrefix = "arXiv",
    primaryClass = "hep-ph",
    doi = "10.1007/JHEP02(2024)234",
    journal = "JHEP",
    volume = "02",
    pages = "234",
    year = "2024"
}

@article{Felder:2000hj,
    author = "Felder, Gary N. and Garcia-Bellido, Juan and Greene, Patrick B. and Kofman, Lev and Linde, Andrei D. and Tkachev, Igor",
    title = "{Dynamics of symmetry breaking and tachyonic preheating}",
    eprint = "hep-ph/0012142",
    archivePrefix = "arXiv",
    reportNumber = "CITA-2000-60, SU-ITP-00-35, IFT-UAM-CSIC-00-40, FT-UAM-00-26, CERN-TH-2000-365",
    doi = "10.1103/PhysRevLett.87.011601",
    journal = "Phys. Rev. Lett.",
    volume = "87",
    pages = "011601",
    year = "2001"
}

@article{Felder:2001kt,
    author = "Felder, Gary N. and Kofman, Lev and Linde, Andrei D.",
    title = "{Tachyonic instability and dynamics of spontaneous symmetry breaking}",
    eprint = "hep-th/0106179",
    archivePrefix = "arXiv",
    reportNumber = "CITA-2001-12, SU-ITP-01-26",
    doi = "10.1103/PhysRevD.64.123517",
    journal = "Phys. Rev. D",
    volume = "64",
    pages = "123517",
    year = "2001"
}

@article{Copeland:2002ku,
    author = "Copeland, Edmund J. and Pascoli, S. and Rajantie, A.",
    title = "{Dynamics of tachyonic preheating after hybrid inflation}",
    eprint = "hep-ph/0202031",
    archivePrefix = "arXiv",
    reportNumber = "DAMTP-2002-1, SUSX-TH-02-002, SISSA-2-2002-EP",
    doi = "10.1103/PhysRevD.65.103517",
    journal = "Phys. Rev. D",
    volume = "65",
    pages = "103517",
    year = "2002"
}

@article{Garcia-Bellido:2007fiu,
    author = "Garcia-Bellido, Juan and Figueroa, Daniel G. and Sastre, Alfonso",
    title = "{A Gravitational Wave Background from Reheating after Hybrid Inflation}",
    eprint = "0707.0839",
    archivePrefix = "arXiv",
    primaryClass = "hep-ph",
    reportNumber = "IFT-UAM-CSIC-07-38",
    doi = "10.1103/PhysRevD.77.043517",
    journal = "Phys. Rev. D",
    volume = "77",
    pages = "043517",
    year = "2008"
}

@article{Dufaux:2008dn,
    author = "Dufaux, Jean-Francois and Felder, Gary and Kofman, Lev and Navros, Olga",
    title = "{Gravity Waves from Tachyonic Preheating after Hybrid Inflation}",
    eprint = "0812.2917",
    archivePrefix = "arXiv",
    primaryClass = "astro-ph",
    reportNumber = "FTUAM-08-25, IFT-UAM-CSIC-08-90",
    doi = "10.1088/1475-7516/2009/03/001",
    journal = "JCAP",
    volume = "03",
    pages = "001",
    year = "2009"
}

@article{Tranberg:2003gi,
    author = "Tranberg, Anders and Smit, Jan",
    title = "{Baryon asymmetry from electroweak tachyonic preheating}",
    eprint = "hep-ph/0310342",
    archivePrefix = "arXiv",
    reportNumber = "ITFA-2003-49",
    doi = "10.1088/1126-6708/2003/11/016",
    journal = "JHEP",
    volume = "11",
    pages = "016",
    year = "2003"
}

@article{Rubio:2019ypq,
    author = "Rubio, Javier and Tomberg, Eemeli S.",
    title = "{Preheating in Palatini Higgs inflation}",
    eprint = "1902.10148",
    archivePrefix = "arXiv",
    primaryClass = "hep-ph",
    doi = "10.1088/1475-7516/2019/04/021",
    journal = "JCAP",
    volume = "04",
    pages = "021",
    year = "2019"
}

@article{Garcia-Bellido:2001dqy,
    author = "Garcia-Bellido, Juan and Ruiz Morales, Ester",
    title = "{Particle production from symmetry breaking after inflation}",
    eprint = "hep-ph/0109230",
    archivePrefix = "arXiv",
    reportNumber = "CERN-TH-2001-254",
    doi = "10.1016/S0370-2693(02)01820-8",
    journal = "Phys. Lett. B",
    volume = "536",
    pages = "193--202",
    year = "2002"
}

@article{Tranberg:2017lrx,
    author = {Tranberg, Anders and T\"ahtinen, Sara and Weir, David J.},
    title = "{Gravitational waves from non-Abelian gauge fields at a tachyonic transition}",
    eprint = "1706.02365",
    archivePrefix = "arXiv",
    primaryClass = "hep-ph",
    reportNumber = "HIP-2017-09-TH",
    doi = "10.1088/1475-7516/2018/04/012",
    journal = "JCAP",
    volume = "04",
    pages = "012",
    year = "2018"
}

@article{Koivunen:2022mem,
    author = {Koivunen, Niko and Tomberg, Eemeli and Veerm\"ae, Hardi},
    title = "{The linear regime of tachyonic preheating}",
    eprint = "2201.04145",
    archivePrefix = "arXiv",
    primaryClass = "astro-ph.CO",
    doi = "10.1088/1475-7516/2022/07/028",
    journal = "JCAP",
    volume = "07",
    number = "07",
    pages = "028",
    year = "2022"
}

@article{Dux:2022kuk,
    author = "Dux, Fr\'ed\'eric and Florio, Adrien and Klari\'c, Juraj and Shkerin, Andrey and Timiryasov, Inar",
    title = "{Preheating in Palatini Higgs inflation on the lattice}",
    eprint = "2203.13286",
    archivePrefix = "arXiv",
    primaryClass = "hep-ph",
    reportNumber = "FTPI-MINN-22-08, UMN-TH-4117/22, CP3-22-28",
    doi = "10.1088/1475-7516/2022/09/015",
    journal = "JCAP",
    volume = "09",
    pages = "015",
    year = "2022"
}

@article{Karam:2021sno,
    author = {Karam, Alexandros and Tomberg, Eemeli and Veerm\"ae, Hardi},
    title = "{Tachyonic preheating in Palatini R 2 inflation}",
    eprint = "2102.02712",
    archivePrefix = "arXiv",
    primaryClass = "astro-ph.CO",
    doi = "10.1088/1475-7516/2021/06/023",
    journal = "JCAP",
    volume = "06",
    pages = "023",
    year = "2021"
}

@article{ATLAS:2017fih,
    author = "Aaboud, Morad and others",
    collaboration = "ATLAS",
    title = "{Search for new high-mass phenomena in the dilepton final state using 36 fb$^{-1}$ of proton-proton collision data at $ \sqrt{s}=13 $ TeV with the ATLAS detector}",
    eprint = "1707.02424",
    archivePrefix = "arXiv",
    primaryClass = "hep-ex",
    reportNumber = "CERN-EP-2017-119",
    doi = "10.1007/JHEP10(2017)182",
    journal = "JHEP",
    volume = "10",
    pages = "182",
    year = "2017"
}

@article{Escudero:2018fwn,
    author = "Escudero, Miguel and Witte, Samuel J. and Rius, Nuria",
    title = "{The dispirited case of gauged U(1)$_{B-L}$ dark matter}",
    eprint = "1806.02823",
    archivePrefix = "arXiv",
    primaryClass = "hep-ph",
    reportNumber = "IFIC/18-21, FTUV-18-0524.0283, IFIC-18-21",
    doi = "10.1007/JHEP08(2018)190",
    journal = "JHEP",
    volume = "08",
    pages = "190",
    year = "2018"
}

@article{Machado:2018nqk,
    author = "Machado, Camila S. and Ratzinger, Wolfram and Schwaller, Pedro and Stefanek, Ben A.",
    title = "{Audible Axions}",
    eprint = "1811.01950",
    archivePrefix = "arXiv",
    primaryClass = "hep-ph",
    reportNumber = "MITP/18-107",
    doi = "10.1007/JHEP01(2019)053",
    journal = "JHEP",
    volume = "01",
    pages = "053",
    year = "2019"
}

@article{Machado:2019xuc,
    author = "Machado, Camila S. and Ratzinger, Wolfram and Schwaller, Pedro and Stefanek, Ben A.",
    title = "{Gravitational wave probes of axionlike particles}",
    eprint = "1912.01007",
    archivePrefix = "arXiv",
    primaryClass = "hep-ph",
    reportNumber = "MITP/19-083",
    doi = "10.1103/PhysRevD.102.075033",
    journal = "Phys. Rev. D",
    volume = "102",
    number = "7",
    pages = "075033",
    year = "2020"
}

@article{Brummer:2024ejc,
    author = {Br\"ummer, Felix and Ferrante, Giacomo and Frigerio, Michele},
    title = "{Hybrid inflation and gravitational waves from accidentally light scalars}",
    eprint = "2406.02531",
    archivePrefix = "arXiv",
    primaryClass = "astro-ph.CO",
    month = "6",
    year = "2024"
}

@article{Tomberg:2021bll,
    author = {Tomberg, Eemeli and Veerm\"ae, Hardi},
    title = "{Tachyonic preheating in plateau inflation}",
    eprint = "2108.10767",
    archivePrefix = "arXiv",
    primaryClass = "astro-ph.CO",
    doi = "10.1088/1475-7516/2021/12/035",
    journal = "JCAP",
    volume = "12",
    number = "12",
    pages = "035",
    year = "2021"
}

@article{He:2020ivk,
    author = "He, Minxi and Jinno, Ryusuke and Kamada, Kohei and Starobinsky, Alexei A. and Yokoyama, Jun'ichi",
    title = "{Occurrence of tachyonic preheating in the mixed Higgs-R$^2$ model}",
    eprint = "2007.10369",
    archivePrefix = "arXiv",
    primaryClass = "hep-ph",
    reportNumber = "DESY 20-126, DESY-20-126, RESCEU-13/20",
    doi = "10.1088/1475-7516/2021/01/066",
    journal = "JCAP",
    volume = "01",
    pages = "066",
    year = "2021"
}

@inproceedings{Buchmuller:2013dja,
    author = "Buchmuller, W. and Domcke, V. and Kamada, K. and Schmitz, K.",
    editor = "{\'A}lvarez-Gaum{\'e}, Luis and Djordjevic, Goran S. and Stojkovic, Dejan",
    title = "{A Minimal Supersymmetric Model of Particle Physics and the Early Universe}",
    eprint = "1309.7788",
    archivePrefix = "arXiv",
    primaryClass = "hep-ph",
    reportNumber = "DESY-13-173, IPMU-13-0188",
    pages = "47--77",
    year = "2013"
}

@article{Suyama:2006sr,
    author = "Suyama, Teruaki and Tanaka, Takahiro and Bassett, Bruce and Kudoh, Hideaki",
    title = "{Black hole production in tachyonic preheating}",
    eprint = "hep-ph/0601108",
    archivePrefix = "arXiv",
    reportNumber = "KUNS-2007, UTAP-527",
    doi = "10.1088/1475-7516/2006/04/001",
    journal = "JCAP",
    volume = "04",
    pages = "001",
    year = "2006"
}

@article{Buchmuller:2012wn,
    author = "Buchmuller, Wilfried and Domcke, Valerie and Schmitz, Kai",
    title = "{Spontaneous B-L Breaking as the Origin of the Hot Early Universe}",
    eprint = "1202.6679",
    archivePrefix = "arXiv",
    primaryClass = "hep-ph",
    reportNumber = "DESY-11-174",
    doi = "10.1016/j.nuclphysb.2012.05.001",
    journal = "Nucl. Phys. B",
    volume = "862",
    pages = "587--632",
    year = "2012"
}

@article{Desroche:2005yt,
    author = "Desroche, Mariel and Felder, Gary N. and Kratochvil, Jan M. and Linde, Andrei D.",
    title = "{Preheating in new inflation}",
    eprint = "hep-th/0501080",
    archivePrefix = "arXiv",
    reportNumber = "SU-ITP-5-02",
    doi = "10.1103/PhysRevD.71.103516",
    journal = "Phys. Rev. D",
    volume = "71",
    pages = "103516",
    year = "2005"
}

@article{Dufaux:2007pt,
    author = "Dufaux, Jean Francois and Bergman, Amanda and Felder, Gary N. and Kofman, Lev and Uzan, Jean-Philippe",
    title = "{Theory and Numerics of Gravitational Waves from Preheating after Inflation}",
    eprint = "0707.0875",
    archivePrefix = "arXiv",
    primaryClass = "astro-ph",
    doi = "10.1103/PhysRevD.76.123517",
    journal = "Phys. Rev. D",
    volume = "76",
    pages = "123517",
    year = "2007"
}

@article{Seto:2001qf,
    author = "Seto, Naoki and Kawamura, Seiji and Nakamura, Takashi",
    title = "{Possibility of direct measurement of the acceleration of the universe using 0.1-Hz band laser interferometer gravitational wave antenna in space}",
    eprint = "astro-ph/0108011",
    archivePrefix = "arXiv",
    doi = "10.1103/PhysRevLett.87.221103",
    journal = "Phys. Rev. Lett.",
    volume = "87",
    pages = "221103",
    year = "2001"
}

@article{Sato:2017dkf,
    author = "Sato, Shuichi and others",
    editor = "Giardini, Domencio and Jetzer, Philippe",
    title = "{The status of DECIGO}",
    doi = "10.1088/1742-6596/840/1/012010",
    journal = "J. Phys. Conf. Ser.",
    volume = "840",
    number = "1",
    pages = "012010",
    year = "2017"
}

@article{Kawamura:2020pcg,
    author = "Kawamura, Seiji and others",
    title = "{Current status of space gravitational wave antenna DECIGO and B-DECIGO}",
    eprint = "2006.13545",
    archivePrefix = "arXiv",
    primaryClass = "gr-qc",
    doi = "10.1093/ptep/ptab019",
    journal = "PTEP",
    volume = "2021",
    number = "5",
    pages = "05A105",
    year = "2021"
}

@article{Kamionkowski:1993fg,
    author = "Kamionkowski, Marc and Kosowsky, Arthur and Turner, Michael S.",
    title = "{Gravitational radiation from first order phase transitions}",
    eprint = "astro-ph/9310044",
    archivePrefix = "arXiv",
    reportNumber = "IASSNS-HEP-93-44, FERMILAB-PUB-93-235-A",
    doi = "10.1103/PhysRevD.49.2837",
    journal = "Phys. Rev. D",
    volume = "49",
    pages = "2837--2851",
    year = "1994"
}

@article{Bea:2021zol,
    author = "Bea, Yago and Casalderrey-Solana, Jorge and Giannakopoulos, Thanasis and Jansen, Aron and Krippendorf, Sven and Mateos, David and Sanchez-Garitaonandia, Mikel and Zilh\~ao, Miguel",
    title = "{Spinodal Gravitational Waves}",
    eprint = "2112.15478",
    archivePrefix = "arXiv",
    primaryClass = "hep-th",
    month = "12",
    year = "2021"
}

@article{Lewicki:2024xan,
    author = "Lewicki, Marek and Merchand, Marco and Sagunski, Laura and Schicho, Philipp and Schmitt, Daniel",
    title = "{Impact of theoretical uncertainties on model parameter reconstruction from GW signals sourced by cosmological phase transitions}",
    eprint = "2403.03769",
    archivePrefix = "arXiv",
    primaryClass = "hep-ph",
    doi = "10.1103/PhysRevD.110.023538",
    journal = "Phys. Rev. D",
    volume = "110",
    number = "2",
    pages = "023538",
    year = "2024"
}

@article{deBoer:2024jne,
    author = "de Boer, Thede and Lindner, Manfred and Trautner, Andreas",
    title = "{Electroweak hierarchy from conformal and custodial symmetry}",
    eprint = "2407.15920",
    archivePrefix = "arXiv",
    primaryClass = "hep-ph",
    month = "7",
    year = "2024"
}

@article{Lyth:1995ka,
    author = "Lyth, David H. and Stewart, Ewan D.",
    title = "{Thermal inflation and the moduli problem}",
    eprint = "hep-ph/9510204",
    archivePrefix = "arXiv",
    reportNumber = "LANCS-TH-9505, RESCEU-16-95, LANCASTER-TH-9505",
    doi = "10.1103/PhysRevD.53.1784",
    journal = "Phys. Rev. D",
    volume = "53",
    pages = "1784--1798",
    year = "1996"
}

@article{Barreiro:1996dx,
    author = "Barreiro, Tiago and Copeland, Edmund J. and Lyth, David H. and Prokopec, Tomislav",
    title = "{Some aspects of thermal inflation: The Finite temperature potential and topological defects}",
    eprint = "hep-ph/9602263",
    archivePrefix = "arXiv",
    reportNumber = "LANCASTER-TH-95-07, CLNS-95-1384, SUSX-TH-96-31",
    doi = "10.1103/PhysRevD.54.1379",
    journal = "Phys. Rev. D",
    volume = "54",
    pages = "1379--1392",
    year = "1996"
}

@article{Schmitt:2024pby,
    author = "Schmitt, Daniel and Sagunski, Laura",
    title = "{QCD-sourced tachyonic phase transition in a supercooled Universe}",
    eprint = "2409.05851",
    archivePrefix = "arXiv",
    primaryClass = "hep-ph",
    doi = "10.1088/1475-7516/2025/02/075",
    journal = "JCAP",
    volume = "02",
    pages = "075",
    year = "2025"
}

@article{Figueroa:2021yhd,
    author = "Figueroa, Daniel G. and Florio, Adrien and Torrenti, Francisco and Valkenburg, Wessel",
    title = "{CosmoLattice: A modern code for lattice simulations of scalar and gauge field dynamics in an expanding universe}",
    eprint = "2102.01031",
    archivePrefix = "arXiv",
    primaryClass = "astro-ph.CO",
    doi = "10.1016/j.cpc.2022.108586",
    journal = "Comput. Phys. Commun.",
    volume = "283",
    pages = "108586",
    year = "2023"
}

@article{Figueroa:2023xmq,
    author = "Figueroa, Daniel G. and Florio, Adrien and Torrenti, Francisco",
    title = "{Present and future of ${\mathcal{C}}$ osmo ${\mathcal{L}}$ attice}",
    eprint = "2312.15056",
    archivePrefix = "arXiv",
    primaryClass = "astro-ph.CO",
    doi = "10.1088/1361-6633/ad616a",
    journal = "Rept. Prog. Phys.",
    volume = "87",
    number = "9",
    pages = "094901",
    year = "2024"
}

@article{Kierkla:2025qyz,
    author = "Kierkla, Maciej and Schicho, Philipp and Swiezewska, Bogumila and Tenkanen, Tuomas V. I. and van de Vis, Jorinde",
    title = "{Finite-temperature bubble nucleation with shifting scale hierarchies}",
    eprint = "2503.13597",
    archivePrefix = "arXiv",
    primaryClass = "hep-ph",
    reportNumber = "CERN-TH-2025-046, HIP-2024-27/TH",
    doi = "10.1007/JHEP07(2025)153",
    journal = "JHEP",
    volume = "07",
    pages = "153",
    year = "2025"
}

@article{Kierkla:2025vwp,
    author = "Kierkla, Maciej and Ramberg, Nicklas and Schicho, Philipp and Schmitt, Daniel",
    title = "{Thermodynamical uncertainties for primordial black holes from cosmological phase transitions}",
    eprint = "2506.15496",
    archivePrefix = "arXiv",
    primaryClass = "hep-ph",
    reportNumber = "SISSA 07/2025/FISI",
    doi = "10.1103/nj27-ltyg",
    journal = "Phys. Rev. D",
    volume = "113",
    number = "9",
    pages = "095024",
    year = "2026"
}

@article{Christiansen:2025xhv,
    author = "Christiansen, Martin and Madge, Eric and Puchades-Ib{\'a}{\~n}ez, Cristina and Ramirez-Quezada, Maura E. and Schwaller, Pedro",
    title = "{Beyond the daisy chain: running and the 3D EFT view of supercooled phase transitions}",
    eprint = "2511.02910",
    archivePrefix = "arXiv",
    primaryClass = "hep-ph",
    reportNumber = "IFT-UAM/CSIC 25-139 and MITP-25-071",
    doi = "10.1007/JHEP05(2026)014",
    journal = "JHEP",
    volume = "05",
    pages = "014",
    year = "2026"
}

@article{Balan:2025uke,
    author = "Balan, Sowmiya and Bringmann, Torsten and Kahlhoefer, Felix and Matuszak, Jonas and Tasillo, Carlo",
    title = "{Sub-GeV dark matter and nano-Hertz gravitational waves from a classically conformal dark sector}",
    eprint = "2502.19478",
    archivePrefix = "arXiv",
    primaryClass = "hep-ph",
    doi = "10.1088/1475-7516/2025/08/062",
    journal = "JCAP",
    volume = "08",
    pages = "062",
    year = "2025"
}

@article{NANOGrav:2023gor,
    author = "Agazie, Gabriella and others",
    collaboration = "NANOGrav",
    title = "{The NANOGrav 15 yr Data Set: Evidence for a Gravitational-wave Background}",
    eprint = "2306.16213",
    archivePrefix = "arXiv",
    primaryClass = "astro-ph.HE",
    doi = "10.3847/2041-8213/acdac6",
    journal = "Astrophys. J. Lett.",
    volume = "951",
    number = "1",
    pages = "L8",
    year = "2023"
}

@article{NANOGrav:2023hde,
    author = "Agazie, Gabriella and others",
    collaboration = "NANOGrav",
    title = "{The NANOGrav 15 yr Data Set: Observations and Timing of 68 Millisecond Pulsars}",
    eprint = "2306.16217",
    archivePrefix = "arXiv",
    primaryClass = "astro-ph.HE",
    doi = "10.3847/2041-8213/acda9a",
    journal = "Astrophys. J. Lett.",
    volume = "951",
    number = "1",
    pages = "L9",
    year = "2023"
}

@article{NANOGrav:2023ctt,
    author = "Agazie, Gabriella and others",
    collaboration = "NANOGrav",
    title = "{The NANOGrav 15 yr Data Set: Detector Characterization and Noise Budget}",
    eprint = "2306.16218",
    archivePrefix = "arXiv",
    primaryClass = "astro-ph.HE",
    doi = "10.3847/2041-8213/acda88",
    journal = "Astrophys. J. Lett.",
    volume = "951",
    number = "1",
    pages = "L10",
    year = "2023"
}

@article{NANOGrav:2023hvm,
    author = "Afzal, Adeela and others",
    collaboration = "NANOGrav",
    title = "{The NANOGrav 15 yr Data Set: Search for Signals from New Physics}",
    eprint = "2306.16219",
    archivePrefix = "arXiv",
    primaryClass = "astro-ph.HE",
    doi = "10.3847/2041-8213/acdc91",
    journal = "Astrophys. J. Lett.",
    volume = "951",
    number = "1",
    pages = "L11",
    year = "2023"
}

@article{NANOGrav:2023hfp,
    author = "Agazie, Gabriella and others",
    collaboration = "NANOGrav",
    title = "{The NANOGrav 15-year Data Set: Constraints on Supermassive Black Hole Binaries from the Gravitational Wave Background}",
    eprint = "2306.16220",
    archivePrefix = "arXiv",
    primaryClass = "astro-ph.HE",
    month = "6",
    year = "2023"
}

@article{NANOGrav:2023tcn,
    author = "Agazie, Gabriella and others",
    collaboration = "NANOGrav",
    title = "{The NANOGrav 15-year Data Set: Search for Anisotropy in the Gravitational-Wave Background}",
    eprint = "2306.16221",
    archivePrefix = "arXiv",
    primaryClass = "astro-ph.HE",
    month = "6",
    year = "2023"
}

@article{NANOGrav:2023pdq,
    author = "Agazie, Gabriella and others",
    collaboration = "NANOGrav",
    title = "{The NANOGrav 15-year Data Set: Bayesian Limits on Gravitational Waves from Individual Supermassive Black Hole Binaries}",
    eprint = "2306.16222",
    archivePrefix = "arXiv",
    primaryClass = "astro-ph.HE",
    month = "6",
    year = "2023"
}

@article{NANOGrav:2023icp,
    author = "Johnson, Aaron D. and others",
    collaboration = "NANOGrav",
    title = "{The NANOGrav 15-year Gravitational-Wave Background Analysis Pipeline}",
    eprint = "2306.16223",
    archivePrefix = "arXiv",
    primaryClass = "astro-ph.HE",
    month = "6",
    year = "2023"
}

@article{Smarra:2023ljf,
    author = "Smarra, Clemente and others",
    title = "{The second data release from the European Pulsar Timing Array: VI. Challenging the ultralight dark matter paradigm}",
    eprint = "2306.16228",
    archivePrefix = "arXiv",
    primaryClass = "astro-ph.HE",
    month = "6",
    year = "2023"
}

@article{Antoniadis:2023lym,
    author = "Antoniadis, J. and others",
    title = "{The second data release from the European Pulsar Timing Array I. The dataset and timing analysis}",
    eprint = "2306.16224",
    archivePrefix = "arXiv",
    primaryClass = "astro-ph.HE",
    doi = "10.1051/0004-6361/202346841",
    month = "6",
    year = "2023"
}

@article{Antoniadis:2023aac,
    author = "Antoniadis, J. and others",
    title = "{The second data release from the European Pulsar Timing Array IV. Search for continuous gravitational wave signals}",
    eprint = "2306.16226",
    archivePrefix = "arXiv",
    primaryClass = "astro-ph.HE",
    month = "6",
    year = "2023"
}

@article{Antoniadis:2023xlr,
    author = "Antoniadis, J. and others",
    title = "{The second data release from the European Pulsar Timing Array: V. Implications for massive black holes, dark matter and the early Universe}",
    eprint = "2306.16227",
    archivePrefix = "arXiv",
    primaryClass = "astro-ph.CO",
    month = "6",
    year = "2023"
}

@article{Antoniadis:2023ott,
    author = "Antoniadis, J. and others",
    title = "{The second data release from the European Pulsar Timing Array III. Search for gravitational wave signals}",
    eprint = "2306.16214",
    archivePrefix = "arXiv",
    primaryClass = "astro-ph.HE",
    month = "6",
    year = "2023"
}

@article{Antoniadis:2023puu,
    author = "Antoniadis, J. and others",
    title = "{The second data release from the European Pulsar Timing Array II. Customised pulsar noise models for spatially correlated gravitational waves}",
    eprint = "2306.16225",
    archivePrefix = "arXiv",
    primaryClass = "astro-ph.HE",
    month = "6",
    year = "2023"
}

@article{Manchester:2013ndt,
    author = "Manchester, R. N.",
    title = "{The International Pulsar Timing Array}",
    eprint = "1309.7392",
    archivePrefix = "arXiv",
    primaryClass = "astro-ph.IM",
    doi = "10.1088/0264-9381/30/22/224010",
    journal = "Class. Quant. Grav.",
    volume = "30",
    pages = "224010",
    year = "2013"
}

@article{Manchester:2012za,
    author = "Manchester, R. N. and others",
    title = "{The Parkes Pulsar Timing Array Project}",
    eprint = "1210.6130",
    archivePrefix = "arXiv",
    primaryClass = "astro-ph.IM",
    doi = "10.1017/pasa.2012.017",
    journal = "Publ. Astron. Soc. Austral.",
    volume = "30",
    pages = "17",
    year = "2013"
}

@article{Reardon:2015kba,
    author = "Reardon, D. J. and others",
    title = "{Timing analysis for 20 millisecond pulsars in the Parkes Pulsar Timing Array}",
    eprint = "1510.04434",
    archivePrefix = "arXiv",
    primaryClass = "astro-ph.HE",
    doi = "10.1093/mnras/stv2395",
    journal = "Mon. Not. Roy. Astron. Soc.",
    volume = "455",
    number = "2",
    pages = "1751--1769",
    year = "2016"
}

@article{Kerr:2020qdo,
    author = "Kerr, Matthew and others",
    title = "{The Parkes Pulsar Timing Array project: second data release}",
    eprint = "2003.09780",
    archivePrefix = "arXiv",
    primaryClass = "astro-ph.IM",
    doi = "10.1017/pasa.2020.11",
    journal = "Publ. Astron. Soc. Austral.",
    volume = "37",
    pages = "e020",
    year = "2020"
}

@article{Perera:2019sca,
    author = "Perera, B. B. P. and others",
    title = "{The International Pulsar Timing Array: Second data release}",
    eprint = "1909.04534",
    archivePrefix = "arXiv",
    primaryClass = "astro-ph.HE",
    doi = "10.1093/mnras/stz2857",
    journal = "Mon. Not. Roy. Astron. Soc.",
    volume = "490",
    number = "4",
    pages = "4666--4687",
    year = "2019"
}

@article{LISACosWG:2022jok,
    author = "Auclair, Pierre and others",
    collaboration = "LISA Cosmology Working Group",
    title = "{Cosmology with the Laser Interferometer Space Antenna}",
    eprint = "2204.05434",
    archivePrefix = "arXiv",
    primaryClass = "astro-ph.CO",
    reportNumber = "LISA CosWG-22-03, FERMILAB-PUB-22-349-SCD",
    month = "4",
    year = "2022"
}

@article{Goncalves:2024lrk,
    author = "Gon\c{c}alves, Jo\~ao and Marfatia, Danny and Morais, Ant\'onio P. and Pasechnik, Roman",
    title = "{Gravitational waves from supercooled phase transitions in conformal Majoron models of neutrino mass}",
    eprint = "2412.02645",
    archivePrefix = "arXiv",
    primaryClass = "hep-ph",
    doi = "10.1007/JHEP02(2025)110",
    journal = "JHEP",
    volume = "02",
    pages = "110",
    year = "2025"
}

@article{Goncalves:2025uwh,
    author = "Gon\c{c}alves, Jo\~ao and Marfatia, Danny and Morais, Ant\'onio P. and Pasechnik, Roman",
    title = "{Supercooled phase transitions in conformal dark sectors explain NANOGrav data}",
    eprint = "2501.11619",
    archivePrefix = "arXiv",
    primaryClass = "hep-ph",
    month = "1",
    year = "2025"
}

@article{Baeza-Ballesteros:2025tme,
    author = "Baeza-Ballesteros, Jorge and Figueroa, Daniel G. and Florio, Adrien and Lizarraga, Joanes and Loayza, Nicol{\'a}s and Marschall, Kenneth and Opferkuch, Toby and Stefanek, Ben A. and Torrent{\'\i}, Francisco and Urio, Ander",
    title = "{The art of simulating the early Universe. Part II. Non-canonical cases {\&} gravitational waves}",
    eprint = "2512.15627",
    archivePrefix = "arXiv",
    primaryClass = "astro-ph.CO",
    reportNumber = "DESY-25-191",
    month = "12",
    year = "2025"
}

@article{Ekstedt:2022bff,
    author = "Ekstedt, Andreas and Schicho, Philipp and Tenkanen, Tuomas V. I.",
    title = "{DRalgo: A package for effective field theory approach for thermal phase transitions}",
    eprint = "2205.08815",
    archivePrefix = "arXiv",
    primaryClass = "hep-ph",
    reportNumber = "HIP-2022-11/TH, NORDITA 2022-030",
    doi = "10.1016/j.cpc.2023.108725",
    journal = "Comput. Phys. Commun.",
    volume = "288",
    pages = "108725",
    year = "2023"
}

@phdthesis{Mojahed:2025umd,
    author = "Mojahed, Martin Aria",
    title = "{Phenomenology of leptogenesis: From cosmological phase transitions to new mechanisms and experimental probes}",
    doi = "10.25358/openscience-13340",
    school = "Mainz U., Johannes Gutenberg University Mainz",
    year = "2025"
}

@article{Gerlach:2026sga,
    author = "Gerlach, Christopher and Schmitt, Daniel and Schwaller, Pedro",
    title = "{Audible Axion Magnetogenesis: Linking Intergalactic Magnetic Fields and Gravitational Waves}",
    eprint = "2605.21092",
    archivePrefix = "arXiv",
    primaryClass = "hep-ph",
    reportNumber = "KA-TP-10-2026, MITP-26-025",
    month = "5",
    year = "2026"
}

@article{Gerlach:2025fkr,
    author = "Gerlach, Christopher and Schmitt, Daniel and Schwaller, Pedro",
    title = "{Supercooled audible axions}",
    eprint = "2504.05386",
    archivePrefix = "arXiv",
    primaryClass = "hep-ph",
    reportNumber = "MITP-25-028",
    doi = "10.1007/JHEP09(2025)185",
    journal = "JHEP",
    volume = "09",
    pages = "185",
    year = "2025"
}

@article{Madge:2023dxc,
    author = "Madge, Eric and Morgante, Enrico and Puchades-Ib{\'a}{\~n}ez, Cristina and Ramberg, Nicklas and Ratzinger, Wolfram and Schenk, Sebastian and Schwaller, Pedro",
    title = "{Primordial gravitational waves in the nano-Hertz regime and PTA data {\textemdash} towards solving the GW inverse problem}",
    eprint = "2306.14856",
    archivePrefix = "arXiv",
    primaryClass = "hep-ph",
    reportNumber = "MITP-23-029",
    doi = "10.1007/JHEP10(2023)171",
    journal = "JHEP",
    volume = "10",
    pages = "171",
    year = "2023"
}

@article{Kierkla:2026bnm,
    author = "Kierkla, Maciej and Lewicki, Marek and Schicho, Philipp and Schmitt, Daniel and Swiezewska, Bogumila",
    title = "{Theoretical uncertainties in reconstructing model parameters with gravitational waves from supercooled phase transitions}",
    eprint = "2607.18233",
    archivePrefix = "arXiv",
    primaryClass = "hep-ph",
    reportNumber = "KA-TP-17-2026",
    month = "7",
    year = "2026"
}

@article{Mansour:2026sdx,
    author = "Mansour, Henda and Gouttenoire, Yann and Kahlhoefer, Felix",
    title = "{Can the universe be matter-dominated after a supercooled first-order phase transition?}",
    eprint = "2607.19469",
    archivePrefix = "arXiv",
    primaryClass = "hep-ph",
    reportNumber = "TTP26-031, P3H-26-059",
    month = "7",
    year = "2026"
}

@article{Binetruy:2012ze,
    author = "Binetruy, Pierre and Bohe, Alejandro and Caprini, Chiara and Dufaux, Jean-Francois",
    title = "{Cosmological Backgrounds of Gravitational Waves and eLISA/NGO: Phase Transitions, Cosmic Strings and Other Sources}",
    eprint = "1201.0983",
    archivePrefix = "arXiv",
    primaryClass = "gr-qc",
    doi = "10.1088/1475-7516/2012/06/027",
    journal = "JCAP",
    volume = "06",
    pages = "027",
    year = "2012"
}

@article{Caprini:2007xq,
    author = "Caprini, Chiara and Durrer, Ruth and Servant, Geraldine",
    title = "{Gravitational wave generation from bubble collisions in first-order phase transitions: An analytic approach}",
    eprint = "0711.2593",
    archivePrefix = "arXiv",
    primaryClass = "astro-ph",
    reportNumber = "CERN-PH-TH-2007-206, SACLAY-T07-142",
    doi = "10.1103/PhysRevD.77.124015",
    journal = "Phys. Rev. D",
    volume = "77",
    pages = "124015",
    year = "2008"
}

@article{Giblin:2014gra,
    author = "Giblin, John T. and Thrane, Eric",
    title = "{Estimates of maximum energy density of cosmological gravitational-wave backgrounds}",
    eprint = "1410.4779",
    archivePrefix = "arXiv",
    primaryClass = "gr-qc",
    doi = "10.1103/PhysRevD.90.107502",
    journal = "Phys. Rev. D",
    volume = "90",
    number = "10",
    pages = "107502",
    year = "2014"
}

@article{Lewicki:2025hxg,
    author = "Lewicki, Marek and Vaskonen, Ville",
    title = "{Impact of cosmic expansion on gravitational wave spectra from strongly supercooled first-order phase transitions}",
    eprint = "2511.15687",
    archivePrefix = "arXiv",
    primaryClass = "astro-ph.CO",
    doi = "10.1016/j.dark.2026.102425",
    journal = "Phys. Dark Univ.",
    volume = "53",
    pages = "102425",
    year = "2026"
}

@article{Caprini:2024hue,
    author = "Caprini, Chiara and Jinno, Ryusuke and Lewicki, Marek and Madge, Eric and Merchand, Marco and Nardini, Germano and Pieroni, Mauro and Roper Pol, Alberto and Vaskonen, Ville",
    collaboration = "LISA Cosmology Working Group",
    title = "{Gravitational waves from first-order phase transitions in LISA: reconstruction pipeline and physics interpretation}",
    eprint = "2403.03723",
    archivePrefix = "arXiv",
    primaryClass = "astro-ph.CO",
    reportNumber = "LISA-COSWG-24-01, CERN-TH-2024-029",
    doi = "10.1088/1475-7516/2024/10/020",
    journal = "JCAP",
    volume = "10",
    pages = "020",
    year = "2024"
}

@article{Breitbach:2018ddu,
    author = "Breitbach, Moritz and Kopp, Joachim and Madge, Eric and Opferkuch, Toby and Schwaller, Pedro",
    title = "{Dark, Cold, and Noisy: Constraining Secluded Hidden Sectors with Gravitational Waves}",
    eprint = "1811.11175",
    archivePrefix = "arXiv",
    primaryClass = "hep-ph",
    reportNumber = "CERN-TH-2018-255, MITP/18-115",
    doi = "10.1088/1475-7516/2019/07/007",
    journal = "JCAP",
    volume = "07",
    pages = "007",
    year = "2019"
}

@article{Schmitz:2020syl,
    author = "Schmitz, Kai",
    title = "{New Sensitivity Curves for Gravitational-Wave Signals from Cosmological Phase Transitions}",
    eprint = "2002.04615",
    archivePrefix = "arXiv",
    primaryClass = "hep-ph",
    reportNumber = "CERN-TH-2020-018",
    doi = "10.1007/JHEP01(2021)097",
    journal = "JHEP",
    volume = "01",
    pages = "097",
    year = "2021"
}

@article{Isoyama:2018rjb,
    author = "Isoyama, Soichiro and Nakano, Hiroyuki and Nakamura, Takashi",
    title = "{Multiband Gravitational-Wave Astronomy: Observing binary inspirals with a decihertz detector, B-DECIGO}",
    eprint = "1802.06977",
    archivePrefix = "arXiv",
    primaryClass = "gr-qc",
    doi = "10.1093/ptep/pty078",
    journal = "PTEP",
    volume = "2018",
    number = "7",
    pages = "073E01",
    year = "2018"
}

@article{Kulejewski:2026rlb,
    author = "Kulejewski, Mateusz and Swiezewska, Bogumila and van de Vis, Jorinde",
    title = "{Tachyonic particle production in strongly supercooled phase transitions}",
    eprint = "2609.26767",
    archivePrefix = "arXiv",
    primaryClass = "hep-ph",
    reportNumber = "CERN-TH-2026-231, HIP-2026-14/TH",
    month = "9",
    year = "2026"
}

@article{Dutka:2025oqt,
    author = "Dutka, Tomasz P. and Jung, Tae Hyun and Shin, Chang Sub",
    title = "{What happens when supercooling is terminated by curvature flipping of the effective potential?}",
    eprint = "2412.15864",
    archivePrefix = "arXiv",
    primaryClass = "hep-ph",
    reportNumber = "CTPU-PTC-24-40",
    doi = "10.1007/JHEP05(2025)182",
    journal = "JHEP",
    volume = "05",
    pages = "182",
    year = "2025"
}

@article{Baeza-Ballesteros:2026uao,
    author = "Baeza-Ballesteros, Jorge and Figueroa, Daniel G. and Florio, Adrien and Loayza, Nicol{\'a}s and Sattler, Franz R. and Torrent{\'\i}, Francisco and Urio, Ander",
    title = "{CosmoLattice 2.0}",
    eprint = "2607.24978",
    archivePrefix = "arXiv",
    primaryClass = "astro-ph.CO",
    reportNumber = "MS-TP-26-22, DESY-26-104",
    month = "7",
    year = "2026"
}

@article{Puchades-Ibanez:2026ksh,
    author = "Puchades-Ib{\'a}{\~n}ez, Cristina and Schwaller, Pedro",
    title = "{The devil in the transition: NLO nucleation and the particle physics behind the PTA signal}",
    eprint = "2609.12098",
    archivePrefix = "arXiv",
    primaryClass = "hep-ph",
    month = "9",
    year = "2026"
}

@article{Tasillo:2026bgp,
    author = "Tasillo, Carlo",
    title = "{Hubble, bubble, toil and trouble: Uncertainties in the nanohertz signal of a classically conformal dark U(1)}",
    eprint = "2611.35099",
    archivePrefix = "arXiv",
    primaryClass = "hep-ph",
    month = "11",
    year = "2026"
}

@article{Kuss:2026hnr,
    author = "Ku{\ss}, Jondalar and Sagunski, Laura and Schmitt, Daniel",
    title = "{Sterile neutrino dark matter and gravitational waves in a supercooled Universe}",
    eprint = "2612.02636",
    archivePrefix = "arXiv",
    primaryClass = "hep-ph",
    reportNumber = "KA-TP-37-2026",
    month = "12",
    year = "2026"
}

@article{Thrane:2013oya,
    author = "Thrane, Eric and Romano, Joseph D.",
    title = "{Sensitivity curves for searches for gravitational-wave backgrounds}",
    eprint = "1310.5300",
    archivePrefix = "arXiv",
    primaryClass = "astro-ph.IM",
    doi = "10.1103/PhysRevD.88.124032",
    journal = "Phys. Rev. D",
    volume = "88",
    number = "12",
    pages = "124032",
    year = "2013"
}
\end{document}